\documentclass[a4paper, UKenglish, cleveref, autoref, thm-restate,numberwithinsect]{lipics-v2021}
\usepackage{arxiv-lipics-v2021}

\hideLIPIcs  

\usepackage{amssymb}
\usepackage{mathtools}

\usepackage{apxproof}

\usepackage{tikz}
\usetikzlibrary{arrows.meta, positioning, backgrounds, fit, shapes.geometric, automata, decorations, calligraphy}
\tikzstyle{state} = [draw, thick, circle, fill = white, inner sep = 3pt, minimum size = 8mm]
\tikzstyle{rectanglestate} = [draw, thick, fill = white, inner sep = 2pt, minimum size = 8mm]
\tikzstyle{transition} = [-Stealth, thick]
\tikzstyle{braceline} = [thick, decorate, decoration={calligraphic brace, amplitude=6pt}] 

\usepackage[colorinlistoftodos]{todonotes}
\usepackage[most]{tcolorbox}

\renewcommand{\vec}[1]{\mathbf{#1}}
\newcommand{\abs}[1]{|#1|}
\newcommand{\set}[1]{\{#1\}}

\newcommand{\NN}{\mathbb{N}}
\newcommand{\Oh}{\mathcal{O}}
\newcommand{\setof}[2]{\set{#1 \mid #2}}
\newcommand{\reaches}{\xrightarrow{}}

\newcommand{\class}[1]{\textsf{#1}}
\newcommand{\expspace}{\class{EXPSPACE}}
\newtheoremstyle{problemstyle}{\topsep}{\topsep}{}{0pt}{\sffamily\bfseries}{}{5pt plus 1pt minus 1pt}%
  {\textcolor{lipicsGray}{$\blacktriangleright$}\nobreakspace\thmname{#1}.\thmnote{ #3}}
\theoremstyle{problemstyle}
\newtheorem*{problem}{Problem}
\theoremstyle{plain}
\newtheoremrep{appendixlemma}[theorem]{Lemma}
\newtheoremrep{appendixtheorem}[theorem]{Theorem}

\newcommand{\Aa}{\mathcal{A}}
\newcommand{\Bb}{\mathcal{B}}

\newcommand{\statesize}[1]{\abs{#1}}

\newcommand{\Sync}{\operatorname{Sync}}
\newcommand{\enc}{\operatorname{enc}}
\newcommand{\addr}{\operatorname{addr}}

\newcommand{\Test}{\mathsf{Test}}
\newcommand{\sig}{\Sigma'}
\newcommand{\disj}{\mathbin{\dot\cup}}

\newcommand{\symDiffWords}{\mathcal{K}} 
\newcommand{\symCom}{{c}} 
\newcommand{\symInd}{\operatorname{ind}} 
\newcommand{\opCom}[1]{\symCom(#1)} 
\newcommand{\opDecompSet}[1]{\alpha(#1)} 
\newcommand{\opDiffWords}[1]{\symDiffWords(#1)} 
\newcommand{\opInd}[1]{\symInd{}(#1)} 
\newcommand{\opLang}[1]{L(#1)} 
\newcommand{\fontProblem}[1]{\textsc{#1}} 
\newcommand{\probPrimeDFA}[1]{\fontProblem{#1Prime-DFA}}
\newcommand{\tA}{\alpha} 
\newcommand{\tB}{\beta} 
\newcommand{\AM}{\mathcal{A}_\mathcal{M}} 
\newcommand{\Ah}{\mathcal{A}_h} 
\newcommand{\Arc}{\mathcal{A}_{r,\symCom}} 

\newtcolorbox{basicstodo}[2][orange]{%
    enhanced, arc=5pt, boxrule=0.5pt,
    colback=#1!20!white, colframe=#1!50!white,
    fontupper=\small, before upper={\small\textbf{#2: }},
    width=\linewidth, left=4pt, right=4pt, top=1pt, bottom=1pt,
    breakable
}
\definecolor{col1}{HTML}{006064} 

\definecolor{col2}{HTML}{0056b3} 

\definecolor{col3}{HTML}{e65100} 

\definecolor{col4}{HTML}{1b5e20} 

\definecolor{col5}{HTML}{b71c1c} 

\title{DFA Primality is EXPSPACE-Complete}

\author{Annika Delb}{RPTU Kaiserslautern, Germany \and Max Planck Institute for Software Systems (MPI-SWS), Kaiserslautern, Germany}{adelb@mpi-sws.org}{https://orcid.org/0009-0008-4534-038X}{}

\author{{\L}ukasz Orlikowski}{Max Planck Institute for Software Systems (MPI-SWS), Kaiserslautern, Germany}{lorlikowski@mpi-sws.org}{0009-0001-4727-2068}{}

\author{Henry Sinclair-Banks}{Max Planck Institute for Software Systems (MPI-SWS), Kaiserslautern, Germany \and \url{http://henry.sinclair-banks.com}}{hsb@mpi-sws.org}{0000-0003-1653-4069}{}

\author{Daniel Alexander Spenner}{TU Dortmund University, Germany}{daniel.spenner@tu-dortmund.de}{https://orcid.org/0009-0001-2784-5914}{}

\author{Karol W\k{e}grzycki}{Max Planck Institute for Informatics (MPI-INF), Saarbr\"{u}cken, Germany}{kwegrzyc@mpi-inf.mpg.de}{0000-0001-9746-5733}{Supported by the Deutsche Forschungsgemeinschaft (DFG, German Research Foundation), project number 559177164.}

\authorrunning{A.~Delb, {\L}.~Orlikowski, H.~Sinclair-Banks, D.~A.~Spenner, and K.~W\k{e}grzycki} 

\Copyright{Annika Delb, {\L}ukasz Orlikowski, Henry Sinclair-Banks, Daniel Alexander Spenner, and Karol W\k{e}grzycki} 



\category{} 

\relatedversion{} 

\funding{\flag[3cm]{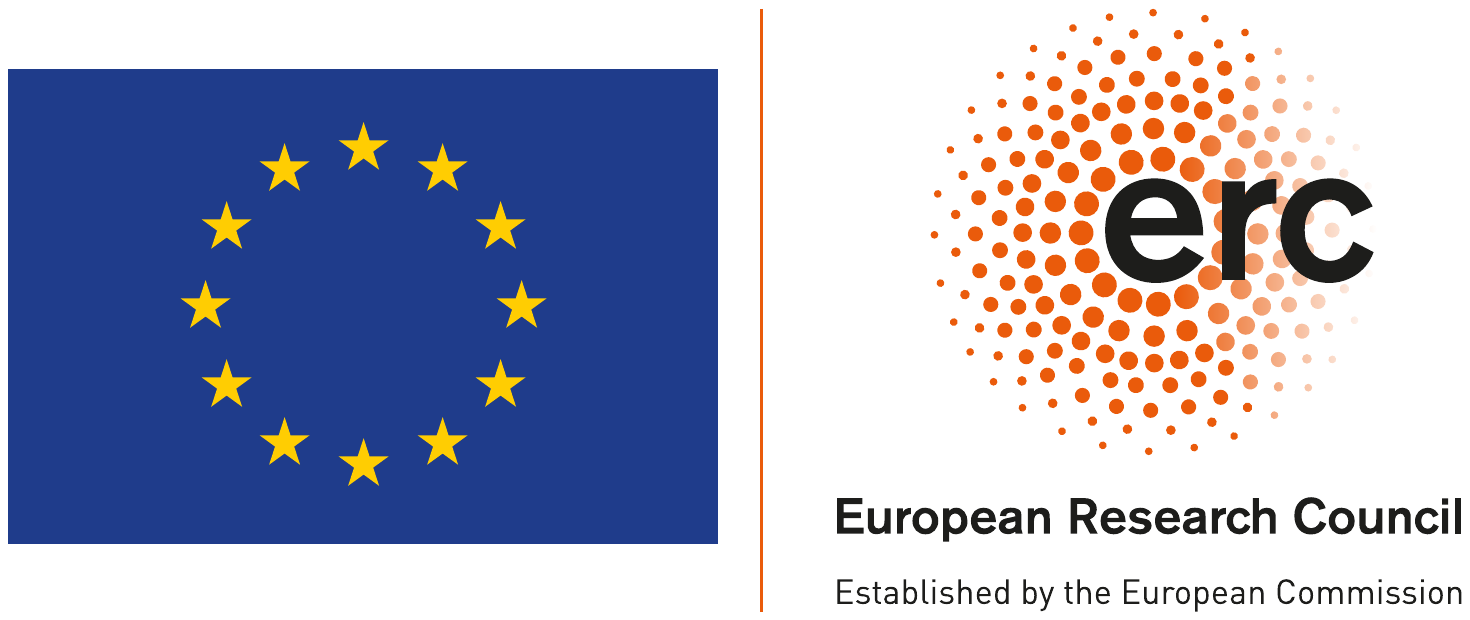}Funded by the European Union (ERC, FINABIS, 101077902). Views and opinions expressed are however those of the author(s) only and do not necessarily reflect those of the European Union or the European Research Council Executive Agency. Neither the European Union nor the granting authority can be held responsible for them.}

\acknowledgements{%
    The main technical work was first done by a large language model (LLM), which extended the ideas of Spenner~\cite{SpennerSTACS27}.
    In preparing this version, the authors used an LLM to help proofread the manuscript and verify the arguments.%
}

\nolinenumbers 

\EventEditors{John Q. Open and Joan R. Access}
\EventNoEds{2}
\EventLongTitle{42nd Conference on Very Important Topics (CVIT 2016)}
\EventShortTitle{CVIT 2016}
\EventAcronym{CVIT}
\EventYear{2016}
\EventDate{December 24--27, 2016}
\EventLocation{Little Whinging, United Kingdom}
\EventLogo{}
\SeriesVolume{42}
\ArticleNo{23}

\begin{document}

\maketitle

\begin{abstract}
A deterministic finite automaton (DFA) is \emph{composite} if there exists a family of strictly smaller DFAs whose languages intersected are equal to the language of the given DFA. Otherwise, the DFA is \emph{prime}.\\
Prime-DFA is the problem of deciding primality for a given DFA. It was defined by Kupferman and Mosheiff in 2015, who proved that it was \class{NL}-hard and in \class{EXPSPACE}. The lower bound was recently improved by Spenner to \class{NP}, who also proved that there exist composite DFAs whose decompositions require exponentially many DFAs.\\
We prove that Prime-DFA is \expspace-complete, matching the original upper bound of Kupferman and Mosheiff.
\end{abstract}

\clearpage

\section{Introduction}
\label{sec:introduction}
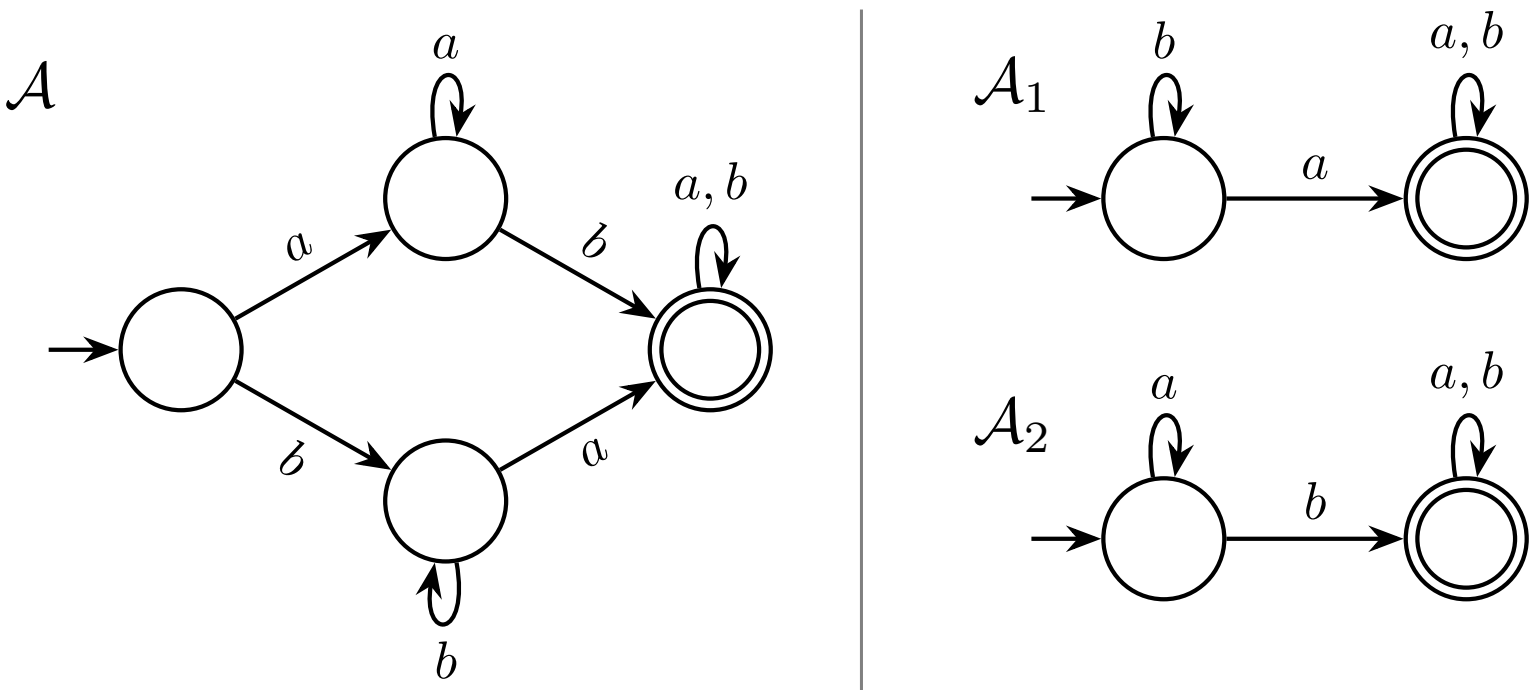
\begin{figure}[t]
    \centering
    \begin{tikzpicture}
    \draw[line width = 0.2mm, gray] (5, 2.25) -- (5, -2.25);
    \node[scale = 1.2] at (-0.5, 1.75) {$\Aa$};
    \node[scale = 1.2] at (6, 1.75) {$\Aa_1$};
    \node[scale = 1.2] at (6, -0.5) {$\Aa_2$};

    \node[state] (q0) at (0.5, 0) {};
    \node (start) at (-0.5, 0) {};
    \draw[transition] (start) edge (q0);

    \node[state] (qa) at (2.25, 1) {};
    \node[state] (qb) at (2.25, -1) {};
    \node[state] (qab) at (4, 0) {};
    \node[draw = black, thick, circle, inner sep = 6.5pt] (qabf) at (4, 0) {};

    \draw[transition] (q0) edge node[above, sloped] {$a$} (qa);
    \draw[transition] (q0) edge node[below, sloped] {$b$} (qb);
    \draw[transition] (qa) edge node[above, sloped] {$b$} (qab);
    \draw[transition] (qb) edge node[below, sloped] {$a$} (qab);
    \draw[transition] (qa) edge[loop above, out = 100, in = 80, distance = 15] node[above] {$a$} (qa);
    \draw[transition] (qb) edge[loop below, out = 280, in = 260, distance = 15] node[below] {$b$} (qb);
    \draw[transition] (qab) edge[loop above, out = 100, in = 80, distance = 15] node[above] {$a, b$} (qab);

    \node[state] (r0) at (7, 1) {};
    \node (startr) at (6, 1) {};
    \draw[transition] (startr) edge (r0);
    \node[state] (r1) at (9, 1) {};
    \node[draw = black, thick, circle, inner sep = 6.5pt] (r1f) at (9, 1) {};
    \draw[transition] (r0) edge node[above] {$a$} (r1);
    \draw[transition] (r0) edge[loop above, out = 100, in = 80, distance = 15] node[above] {$b$} (r0);
    \draw[transition] (r1) edge[loop above, out = 100, in = 80, distance = 15] node[above] {$a, b$} (r1);

    \node[state] (p0) at (7, -1.25) {};
    \node (startp) at (6, -1.25) {};
    \draw[transition] (startp) edge (p0);
    \node[state] (p1) at (9, -1.25) {};
    \node[draw = black, thick, circle, inner sep = 6.5pt] (p1f) at (9, -1.25) {};
    \draw[transition] (p0) edge node[above] {$b$} (p1);
    \draw[transition] (p0) edge[loop above, out = 100, in = 80, distance = 15] node[above] {$a$} (p0);
    \draw[transition] (p1) edge[loop above, out = 100, in = 80, distance = 15] node[above] {$a, b$} (p1);
\end{tikzpicture}
    \caption{
        The four-state minimal DFA~$\Aa$ that accepts the words over $\{a,b\}$ containing both $a$ and $b$, and its decomposition into the two-state DFAs $\Aa_1$ and $\Aa_2$ with $L(\Aa) = L(\Aa_1) \cap L(\Aa_2)$.
        }
    \label{fig:intro-example}
\end{figure}

A \emph{decomposition} of a DFA~$\Aa$ is a non-empty finite family of DFAs $\Aa_1,\ldots,\Aa_t$ over the same alphabet, each with strictly fewer states than~$\Aa$, such that $L(\Aa)=\bigcap_{i=1}^{t}L(\Aa_i)$, where $L(\cdot)$ denotes the recognised language.
We call the members of the family \emph{factors}.
The DFA~$\Aa$ and its language are \emph{composite} if such a decomposition exists and \emph{prime} otherwise (see \cref{fig:intro-example} for a basic example).
The problem \probPrimeDFA{} asks whether the minimal equivalent of a given DFA is prime.

It is well-known that, for every regular language, there is a canonical minimal DFA recognising this language.
Thus, to represent a regular language with \textit{just one} DFA, the corresponding minimal DFA is the smallest possible option.
The question behind DFA compositionality is: can we represent a given regular language by using \textit{several} DFAs with fewer states than the corresponding minimal DFA.

Kupferman and Mosheiff introduced DFA primality and provided basic complexity bounds: the problem is \class{NL}-hard and in \expspace~\cite[Theorems~2.4 and~2.5]{KupfermanM15}.
Recently, Spenner proved \class{NP}-hardness via a direct SAT reduction~\cite[Theorem~3.1]{Spenner26}. 
Even more recently, Ruszil uploaded a preprint claiming \class{PSPACE}-hardness of \probPrimeDFA{}~\cite{Ruszil26}. In this work, we completely
settle the complexity of \probPrimeDFA{} by matching the original upper bound.

\begin{theorem}\label{the:main}
    \probPrimeDFA{} is \expspace-complete. \lipicsEnd
\end{theorem}

The result is surprising as one would expect \probPrimeDFA{} to be
\class{PSPACE}-complete.
Indeed, there was a longstanding conjecture that every
composite minimal DFA has a decomposition with polynomially many factors in its
number of states.
This conjecture would place \probPrimeDFA{} in \class{PSPACE}~\cite[Section~4]{KupfermanM15}.
However, Spenner~\cite{SpennerSTACS27} very recently refuted the polynomial width conjecture by constructing a family of composite DFAs for which every decomposition requires exponentially
many factors with exactly one fewer state than the original DFA.
This result offers the first hint that \probPrimeDFA{} might not be in \class{PSPACE}.

\paragraph*{Our techniques}
The \class{EXPSPACE}-hardness proof presented here uses safety DFAs with an accepting sink, that is, DFAs whose only rejecting state is a rejecting sink and who, in addition to this rejecting sink, additionally possess an accepting sink.
This subclass of DFAs was already used in \cite{Spenner26,SpennerSTACS27} to prove \class{NP}-hardness of \probPrimeDFA{} and that DFAs may have exponential width. 
In contrast to \cite{Spenner26,SpennerSTACS27}, the DFAs we consider are not ``almost acyclic''.

As already observed in~\cite{Spenner26,SpennerSTACS27}, using this subclass of DFAs allows us to restrict the candidate decomposition factors that need consideration.
Namely, only the candidate factors that are themselves safety DFAs with an accepting sink are relevant. 
This restriction can be exploited to make fairly precise statements about the runs of the candidate factors on specific words crucial for the hardness proof.
We believe that it is somewhat surprising that this approach carries over from the \class{NP}-hardness proof in \cite{Spenner26} to the \class{EXPSPACE}-hardness presented here.

Our reduction proceeds via two intermediate problems.
Our first intermediate problem is intersection non-emptiness for DFAs with parametric alphabet symbols.
This problems asks whether there is a word accepted under every Boolean valuation, where a valuation fixes one transition map for each letter?
In \cref{thm:indexed}, we show that this problem is \expspace-hard: the valuation bits select a tape cell of an encoded computation to check, so acceptance under every valuation checks all cells.
\Cref{thm:reduction} reduces this to synchronisation of DFAs with parametric transitions.
This synchronisation problem asks whether there exists a word that is accepted by a DFA, starting from any state, under any completion of its ``parametric transitions'' (transitions with unspecified destination states).
In this reduction, a test prefix sends every run that makes inconsistent choices for the destinations of the parametric alphabet symbols for the same letter to an accepting sink.
We then remove the requirement that the synchronising word has a fixed regular format.

\begin{figure}[t]
    \centering
    \begin{tikzpicture}
    \node[state] (f) at (0, 0) {$f$};
    \node (start) at (-1, 0) {};
    \draw[transition] (start) edge (f);

    \node[state] (r1) at (2, 1) {$r_1$};
    \node[state] (r2) at (4, 1) {$r_2$};
    \node[state] (g) at (2, -1.25) {$g$};
    \node[state] (h) at (4, -1.25) {$h$};
    \node[state] (top) at (6, 1) {$\top$};
    \node[state] (bot) at (6, -1.25) {$\bot$};

    \begin{scope}[on background layer]
        \node[draw = gray, dashed, rounded corners = 6pt, inner sep = 5pt, fit = (r1) (r2)] (M) {};
    \end{scope}
    \node[anchor = north west] at (M.south west) {$\mathcal{M}$};

    \draw[transition] (f) edge node[above, sloped] {$\tA$} (r1);
    \draw[transition] (r1) edge node[above] {$\tA$} (r2);
    \draw[transition] (r2) edge[out = 120, in = 90, distance = 35] node[above] {$\tA$} (f);

    \draw[transition] (r1) edge[bend right = 30] node[below] {$\pi$} (r2);
    \draw[transition] (r2) edge[loop above, out = 70, in = 40, distance = 15] node[right] {$\pi$} (r2);

    \draw[transition] (r2) edge node[below] {$\tB$} (top);
    \draw[transition] (r1) edge[out = -90, in = 160] node[below left = -2pt, pos = 0.4] {$\tB$} (h);

    \draw[transition] (f) edge node[below, sloped] {$\tB$} (g);
    \draw[transition] (g) edge[loop below, out = 260, in = 280, distance = 15] node[below] {$\pi$} (g);
    \draw[transition] (g) edge node[below] {$\tB$} (h);
    \draw[transition] (h) edge node[below] {$\tB$} (bot);
    \draw[transition] (h) edge node[above, sloped, pos = 0.65] {$\pi, \tA$} (top);

    \draw[transition] (top) edge[loop right, out = 10, in = -10, distance = 15] node[right] {$\Sigma$} (top);
    \draw[transition] (bot) edge[loop right, out = 10, in = -10, distance = 15] node[right] {$\Sigma$} (bot);
\end{tikzpicture} 
    \caption{
        The DFA $\AM$ of \cref{sec:reductionToPrimeDFA} for a small instance~$\mathcal{M}$ with states $r_1, r_2$, one letter~$\pi$ and target set $T = \{r_2\}$.
        The dashed box contains the states of~$\mathcal{M}$ and its $\pi$-transitions.
        All states except~$\bot$ are accepting, and transitions that are not drawn lead to~$\bot$.
        Reading $\tA^i$ from~$f$ leads to~$r_i$, and a word~$x$ over the letters of~$\mathcal{M}$ is encoded as $\tB x \tB \tB$, which $\AM$ rejects along $f \to g \to h \to \bot$.
        }
    \label{fig:intro-reduction}
\end{figure}
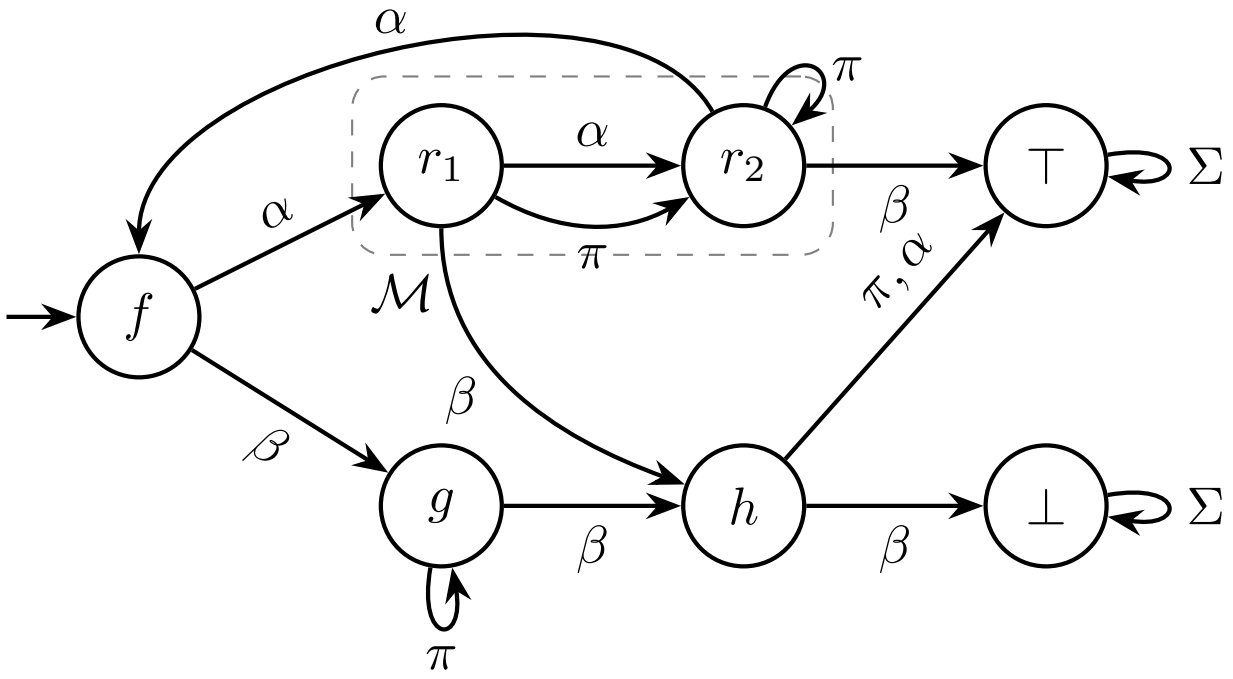

The final reduction, in \cref{sec:reductionToPrimeDFA}, constructs a DFA that rejects encodings of words over the synchronisation alphabet (see \cref{fig:intro-reduction}).
If there is no synchronising word, then for every such word~$x$ there is a starting state and a completion under which reading~$x$ ends outside the target set.
The factor for that starting state and completion rejects the encoding of~$x$.
These factors, together with one additional factor obtained by deleting a state, form a decomposition of the constructed DFA.

\paragraph*{Related work}
As mentioned, \probPrimeDFA{} was introduced in \cite{KupfermanM15}, where it was shown to be it is \class{NL}-hard and in \expspace~\cite[Theorems~2.4 and~2.5]{KupfermanM15}.
\class{NP}-hardness was proven in \cite{Spenner26}.
And very recently, a preprint claimed \class{PSPACE}-hardness \cite{Ruszil26}.

A line of research considered the compositionality of DFA fragments.
For unary DFAs, primality is decidable in deterministic logarithmic space~\cite{JeckerKM20}.
It is in \class{NL} for commutative permutation DFAs~\cite{JeckerMW21} and for
minimal DFAs recognising ideals~\cite{BerryHJ26}.
For DFAs recognising finite languages, it is \class{NL}-complete even over a
binary alphabet~\cite{Spenner23}.

And as mentioned, the literature considered the width of composite DFAs, that is, the number of DFAs required to decompose a given DFA.
There, \cite{SpennerSTACS27} proved the existence of DFAs with exponential width, improving on the sulinear widths in \cite{JeckerKM20,JeckerMW21}.
Additionally, \cite{KupfermanM15,JeckerMW21,BerryHJ26,SpennerSTACS27} also analysed the width of various DFA fragments, among them unary DFAs, permutation DFAs, DFAs recognizing ideals, and DFAs recognizing finite languages.

A decomposition can use more states in total than the minimal DFA (see~\cite[Example~4.1]{KupfermanM15}). Motivated by this, Jecker et al.~\cite[Section~6]{JeckerMW21} propose the \emph{compression
problem}, which asks whether a minimal DFA admits a decomposition whose factors
together use strictly fewer states.


\section{Preliminaries}
\label{sec:preliminaries}
By $\NN$, we denote the set of
nonnegative integer (natural) numbers. For $a, b \in \NN$, we define
$[a, b] \coloneqq \setof{x \in \NN}{a \leq x \leq b}$ and, for $a \in \NN$ we define $[a] \coloneqq [1, a]$. We denote disjoint union by $\disj$. Products of words denote concatenation in the indicated order.

All alphabets are finite and nonempty. A DFA is a tuple $\Aa=(Q,\Sigma,q_0,\delta,F)$, with a finite nonempty state set $Q$, alphabet $\Sigma$, initial state $q_0\in Q$, total transition function $\delta\colon Q\times\Sigma\to Q$, and accepting set $F\subseteq Q$.
We extend $\delta$ to words by $\delta(q,\varepsilon)=q$ and $\delta(q,wa)=\delta(\delta(q,w),a)$ for $w\in\Sigma^*$ and $a\in\Sigma$.
We write $q\xrightarrow{w}q'$ if $\delta(q,w)=q'$.
The language of~$\Aa$ is $L(\Aa)=\setof{w\in\Sigma^*}{\delta(q_0,w)\in F}$, and its size $\statesize{\Aa} = \abs{Q}$ is the number of its states. 
A~DFA $\Aa$ is \emph{minimal} if there does not exist a DFA $\Bb$ such that $\opLang{\Bb} = \opLang{\Aa}$ and $\statesize{\Bb} < \statesize{\Aa}$.
In other words, a DFA is minimal is there are no smaller DFAs recognising the same language. It is well known that, for every regular language $L$, there exists a canonical minimal DFA $\Aa$ such that $L = L(\Aa)$. We define the \emph{index} $\opInd{L}$ of $L$ to be the size of this canonical minimal $\Aa$, i.e. $\opInd{L} = |A|$. And for some DFA $\Aa$, the \emph{index} of $\Aa$ is the index of the language of $\Aa$. We write $\opInd{\Aa}$ for $\opInd{L(\Aa)}$. Note that $\Aa$ is minimal if and only if $|A| = \opInd{\Aa}$.

A \emph{sink} is a state that loops on every letter. 
A DFA is called a \emph{safety DFA} if it recognises a prefix-closed language.
Minimal safety DFAs have two key properties: (1) every state is reachable, and (2) for every rejecting state $q$, there does not exist a word that reaches an accepting state from $q$ (its language would otherwise not be prefix-closed). 
Accordingly, minimal safety DFAs that reject at least one word have exactly one rejecting sink. 
Furthermore, minimal DFAs have at most one accepting sink (two accepting sinks would contradict minimality).

A DFA $\Aa$ is \emph{composite} if there exists a family of DFAs $\Bb_1, \ldots, \Bb_n$ such that $|\Bb_i| < \opInd{\Aa}$ for all $i$ and $\opLang{\Aa} = \opLang{\Bb_1} \cap \cdots \cap \opLang{\Bb_n}$.  
Otherwise $\Aa$ is \emph{prime}.

\begin{problem} \probPrimeDFA{}. \hfill
    \begin{description}
        \item[\hspace{1.15em}Input:] A DFA $\Aa$.
        \item[\hspace{1.15em}Question:] Is $\Aa$ prime? \lipicsEnd
    \end{description}
\end{problem}

\subsection{DFA Decompositions}\label{sec:dfa-decompositions}
For a DFA $\Aa$, let $\opDecompSet{\Aa}$ be its set of \emph{candidate factors}, that is, the DFAs $\Bb$ over the same alphabet with $|\Bb| < \opInd{\Aa}$ and $L(\Aa)\subseteq L(\Bb)$. Thus, $\opDecompSet{\Aa} = \{\Bb \mid \Bb \text{ is a DFA with } |\Bb| < \opInd{\Aa} \text{ and } L(\Aa) \subseteq L(\Bb)\}$.

\begin{observation}[C.f.~{\cite[Theorem 2.2]{KupfermanM15}}]\label{obs:rejected-word-criterion}
    A minimal DFA~$\Aa$ is composite if and only if $\opDecompSet{\Aa}$ is non-empty and every word rejected by~$\Aa$ is rejected by some $\Aa'\in\opDecompSet{\Aa}$.\lipicsEnd
\end{observation}
\begin{proof}
    If $\Aa$ is composite, then any decomposition supplies the factors in $\opDecompSet{\Aa}$ that reject the words rejected by $\Aa$.
    Conversely, if every word rejected by $\Aa$ is rejected by some candidate factor $\Aa'$, then $\Aa$ is composite because the intersection of all $\opLang{\Aa'}$ equals $\opLang{\Aa}$ (given that $\opLang{\Aa'} \supseteq \opLang{\Aa}$, for every candidate factor $\Aa'$).
    The non-emptiness of $\opDecompSet{\Aa}$ covers the one-state DFAs (which are prime).
\end{proof}

\subsection{Intermediate Models and Decision Problems}
\begin{definition} \label{def:dfa-with-parametric-alphabet-symbols}
    A \emph{DFA with parametric alphabet symbols} is a modified DFA $\Aa = (\Sigma, Q, q_0, T, F)$ whose transition function is determined by a parameter $\vec{v} \in \set{0,1}^\Sigma$.
    Precisely, \hbox{$T = (\tau_{a,b})_{a \in \Sigma, b \in \set{0,1}}$} consists of maps $\tau_{a,b} : Q \to Q$ that define the transitions over the parametric alphabet symbols; here $b = \vec{v}[a]$ represents the parameter for the symbol $a \in \Sigma$.
    Each valuation $\vec{v} \in \set{0, 1}^{\Sigma}$ defines the complete DFA:
    \begin{equation*}
        \mathcal \Aa_{\vec{v}} = (\Sigma, Q, q_0, T_\vec{v}, F), \text{ where }
        T_\vec{v}(q,a) = \tau_{a, \vec{v}[a]}(q).\lipicsEnd
    \end{equation*}
\end{definition}
\begin{problem} DFA with parametric alphabet symbols intersection non-emptiness. \hfill
    \begin{description}
        \item[\hspace{1.15em}Input:] A DFA with parametric alphabet symbols $\Aa$.
        \item[\hspace{1.15em}Question:] Is it true that $\bigcap_\vec{v} L(\mathcal \Aa_\vec{v}) \neq \emptyset$?\lipicsEnd
    \end{description}
\end{problem}

\begin{definition} \label{def:dfa-with-parametric-transitions}
    A \emph{DFA with parametric transitions} is a modified DFA $\Aa = (\Sigma, Q, \delta, F)$ without a specified starting state and with a partial transition function $\delta : Q \times \Sigma \rightharpoonup Q$.
    Let $c: Q \times \Sigma \rightharpoonup Q$ be a partial transition function that is defined when $\delta$ is not defined; we call $c$ a \emph{completion} of $\delta$.
    Together, $\delta$ and $c$ can be combined into the complete transition function
    \begin{equation*}
        \delta_c(q, a) \coloneqq 
        \begin{cases}
            \delta(q, a)    & \text{if $\delta$ is defined for $q$ and $a$,} \\
            c(q, a)         & \text{otherwise.}
        \end{cases}
    \lipicsEnd
    \end{equation*}
\end{definition}

We are interested in a certain kind of synchronisation problem for DFAs with parametric transitions.
Let $\Sync(\Aa)$ denote the set of words $w$ such that, for every starting states $q \in Q$ and for every completion $c$, the word $w$ leads to an accepting state from $q$: $\delta_c(q, w) \in F$.
In other words, $\Sync{\Aa}$ is non-empty if there exists a word that is accepted by $\Aa$ no matter the starting state and regardless of the completion. 

\begin{problem} Synchronisation of DFAs with parametric transitions. \hfill
    \begin{description}
        \item[\hspace{1.15em}Input:] A DFA with parametric transitions $\Aa$.
        \item[\hspace{1.15em}Question:] Is it true that $\Sync{\Aa} \neq \emptyset$.\lipicsEnd
    \end{description}
\end{problem}

\section{Reducing Turing Machines to DFAs with Parametric Alphabet Symbols }
\label{sec:turing_to_indexed}
In this section we show that DFA with parametric alphabet symbols non-emptiness is \expspace-hard.

\begin{appendixtheoremrep}\label{thm:indexed}
    DFA with parametric alphabet symbols intersection non-emptiness is \expspace-hard.\lipicsEnd
\end{appendixtheoremrep}
We prove \Cref{thm:indexed} by showing that, for any language $L \in \expspace$, given a word $x$, there is a polynomial time reduction from deciding whether $x \in L$ to boolean-parametric DFA intersection. Since $L \in \expspace$, there exists a deterministic Turing machine $M_L = (Q_L, \Gamma, \mu, q_I, q_A, q_R)$ and a polynomial $p$ such that $M_L$ decides whether $x \in L$ using at most $2^{p(|x|)}$ cells. Increasing $p$ if necessary, let us fix $k \coloneqq p(|x|)\geq1$ with $2^k>|x|$.
We assume that \(x\neq\varepsilon\), since the empty input can be mapped to a fixed yes- or no-instance according to whether \(\varepsilon\in L\).
Our goal is to construct an instance $\mathcal A=(Q,\Sigma,q_0,T,F)$ of the boolean-parametric intersection problem which has a positive answer if and only if $M_L$ accepts $x$. Moreover, a word in $\bigcap_v L(\mathcal A_v)$, where $\mathcal A_v$ is the complete DFA defined for the valuation $v\in\{0,1\}^{\Sigma}$, will correspond to the encoding of the run of $M_L$.

\subparagraph{Alphabet of a DFA with parametric alphabet symbols.}
We start by defining $\Sigma$, i.e., the alphabet of $\mathcal{A}$. It consists of
\begin{itemize}
    \item $\Gamma$, i.e., the alphabet of a Turing machine $M_L$
    \item $\Gamma \times Q_L$, which will encode the content of a cell under the head together with the current state 
    \item $\set{0,1} \cup \setof{a_i}{i \in [0, k-1]}$, which will encode the address of a cell
    \item delimiter symbols $\set{:, ;, \#}$.
\end{itemize}
Formally, we set
\[\Sigma \coloneqq \Gamma \disj (\Gamma \times Q_L) \disj \set{0,1} \disj \setof{a_i}{i \in [0, k-1]} \disj \set{:, ;, \#}.\]

Observe that the size of $\Sigma$ is polynomial in the input, i.e. $|x|$; thus it can be listed in polynomial time. For simplicity, let us set $\Lambda = \Gamma \cup \Gamma \times Q_L$.

\subparagraph{Encoding configurations and runs of the Turing machine $M_L$.}
Observe that we can see each configuration of a Turing machine $M_L$, which is present on the run of $M_L$ on input $x$, as a string $\lambda_0\lambda_1 \ldots \lambda_{2^k-1} \in \Lambda^*$. Concretely, if cell $i$ is the current position of the head then $\lambda_i = (\lambda, q)$, where $\lambda$ is the current letter in the $i$th cell and $q$ is the current state. Otherwise, $\lambda_i \in \Gamma$ is the current letter in the $i$th cell. 

Now, we encode a configuration $c = \lambda_0\lambda_1 \ldots \lambda_{2^k-1} \in \Lambda^*$ in a suitable form for us. Intuitively, before the content of cell $i$ we also include the binary encoding of the address of the cell. For $j \in [0, 2^k-1]$ let $\addr(j) = \prod_{i\in [0, k-1]} a_ib_i$ where, for each $i \in [0,k-1]$, $b_i \in \set{0,1}$ and $j = \sum_{i \in [0,k-1]} b_i \cdot 2^i$. Then we can encode the configuration $c$ as 
\[\enc(c) = \prod_{i \in [0, 2^k-1]} (\addr(i): \lambda_i;)\#.\] Finally, we can encode a run 
\[\rho = c_0 \reaches c_1 \reaches \ldots \reaches c_T\]
of the machine $M_L$ by 
\[\enc(\rho) = \prod_{i \in [0,T]}\enc(c_i).\]

The goal of the instance $\mathcal A=(Q,\Sigma,q_0,T,F)$ is that a word $w \in \bigcap_v L(\mathcal A_v)$, where $\mathcal A_v$ is the complete DFA defined for the valuation $v\in\{0,1\}^{\Sigma}$, will correspond to the encoding of the run of $M_L$. Therefore, using $\Aa$ we need to check that $w$ satisfies the following conditions.
\begin{enumerate}
    \item $w$ ends with a letter $\#$\label{cond:turing_1}
    \item $w$ has a similar form to the encoding of the run, i.e., every infix $u$ of $w$ between the two consecutive letters $\#$ (or before the first $\#$) is of the form $u = \addr(0):\lambda_0; \prod_{j \in [1,n]}(\addr(i_j):\lambda_j;)$, for some $n \in \NN$ and $\lambda_j \in \Lambda$, for every $j \in [0,n]$\label{cond:turing_2}
    \item no encoded configuration contains two head positions, i.e., every infix $u$ of $w$ between the two consecutive letters $\#$ (or before the first $\#$) contains exactly one $\lambda_j \in \Gamma \times Q_L$ and the last encoded configuration contains an accepting state\label{cond:turing_3}
    \item letters before the first $\#$ can encode the initial configuration, i.e., the order of letters from $\Lambda$ before the first $\#$ is consistent with the initial configuration\label{cond:turing_4}
    \item every encoded configuration contains all cells encoded, i.e., every infix $u$ of $w$ between the two consecutive letters $\#$ (or before the first $\#$) is of the form $\prod_{i \in [0, 2^k-1]} (\addr(i): \lambda_i;)$, for $\lambda_i \in \Gamma \cup \Gamma \times Q_L$
    \label{cond:turing_5}
    \item configurations are updated correctly, i.e., two consecutive configurations in the run encoded by $w$ are consistent with the steps of the Turing machine $M_L$\label{cond:turing_6}
\end{enumerate}
Conditions~\ref{cond:turing_1}--\ref{cond:turing_4} can be checked by ordinary DFAs
of polynomial size. For Conditions~\ref{cond:turing_5} and~\ref{cond:turing_6},
we use DFAs with parametric alphabet symbols: each valuation $v\in\{0,1\}^{\Sigma}$
selects the tape cell $j=\sum_{i=0}^{k-1}v(a_i)\cdot 2^i$.
For Condition~\ref{cond:turing_5}, the corresponding complete DFA $\Aa_v$ checks
that each encoding of cell $j$ is followed by that of cell $j+1$, or by $\#$ if
$j$ is the last cell. For Condition~\ref{cond:turing_6}, it checks that cell $j$
is updated according to the transition function of $M_L$ between consecutive
configurations. Requiring $w\in\bigcap_v L(\Aa_v)$ enforces
these checks for every tape cell, so $w$ encodes an accepting run of $M_L$.
We give the detailed construction of the automata checking these conditions,
together with the correctness proof in~\cref{proof:indexed}.

\begin{appendixproof}
\phantomsection\label{proof:indexed}
Recall that our goal is to construct an instance $\Aa=(Q,\Sigma,q_0,T,F)$ such that
$w\in\bigcap_v L(\Aa_v)$ exactly when $w$ encodes an accepting run of $M_L$ on $x$.
Here $\Aa_v$ is the complete DFA induced by the valuation $v\in\{0,1\}^{\Sigma}$.
For the reader's convenience, we repeat the six conditions from
Section~\ref{sec:turing_to_indexed} that characterise these encodings.
\begin{enumerate}
    \item $w$ ends with a letter $\#$
    \item $w$ has a similar form to the encoding of the run, i.e., every infix $u$ of $w$ between the two consecutive letters $\#$ (or before the first $\#$) is of the form $u = \addr(0):\lambda_0; \prod_{j \in [1,n]}(\addr(i_j):\lambda_j;)$, for some $n \in \NN$ and $\lambda_j \in \Lambda$, for every $j \in [0,n]$
    \item no encoded configuration contains two head positions, i.e., every infix $u$ of $w$ between the two consecutive letters $\#$ (or before the first $\#$) contains exactly one $\lambda_j \in \Gamma \times Q_L$ and the last encoded configuration contains an accepting state
    \item letters before the first $\#$ can encode the initial configuration, i.e., the order of letters from $\Lambda$ before the first $\#$ is consistent with the initial configuration
    \item every encoded configuration contains all cells encoded, i.e., every infix $u$ of $w$ between the two consecutive letters $\#$ (or before the first $\#$) is of the form $\prod_{i \in [0, 2^k-1]} (\addr(i): \lambda_i;)$, for $\lambda_i \in \Gamma \cup \Gamma \times Q_L$
    \item configurations are updated correctly, i.e., two consecutive configurations in the run encoded by $w$ are consistent with the steps of the Turing machine $M_L$
\end{enumerate}
We now construct the automata checking these conditions.

\subparagraph{Small regular conditions.}
The first four conditions on $w$ can be described by DFAs, which can be constructed in polynomial time in $|x|$. Thus, by taking the product of these automata, we can in polynomial time construct a DFA $\Aa_1$ which accepts only words satisfying conditions \ref{cond:turing_1}-\ref{cond:turing_4}. Thus, we describe how to construct a DFA for each condition \ref{cond:turing_1}-\ref{cond:turing_4}. Moreover, observe that $\Aa_1$ can be treated as a DFA with parametric alphabet symbols.

For \ref{cond:turing_1} and \ref{cond:turing_2}, let $R_1 = \prod_{i \in [0, k-1]}[a_i(0+1)]$; then it is enough to construct a DFA for 
\[L((\addr(0):\Lambda;(R_1:\Lambda;)^*\#)^+).\]
Since the DFA for $R_1$ has $\Oh(k)$ states, we can construct a DFA for this language with $\Oh(k)$ states in polynomial time in $|x|$.

For \ref{cond:turing_3} it is enough to construct a DFA which counts how many letters from $\Gamma \times Q_L$ have been read and records whether a letter from $\Gamma \times {q_A}$, where $q_A$ is the accepting state, has been read since the last $\#$ (or the beginning of the word before the first $\#$). The first counter is reset every time a letter $\#$ is read and the second counter is reset every time a letter following $\#$ is read. If at any point the first counter reaches value two the word is rejected. Moreover, if a $\#$ is read the counter should be equal to one; otherwise we reject, as we want to verify that there is exactly one letter from $\Gamma \times Q_L$. Similarly, if the second counter is zero when the word ends, the word is rejected. In other cases the word is accepted. Thus, such an automaton has $\Oh(1)$ states and can be constructed in polynomial time.

Finally, for \ref{cond:turing_4}, let
$\lambda_0\lambda_1\ldots\lambda_{2^k-1} \in \Lambda^*$
be the initial configuration of $M_L$ on input $x$.
The word $\lambda_0\lambda_1\ldots\lambda_{|x|-1}$
represents the input $x$, with $\lambda_0$ additionally
keeping the initial state.
For all $i \in [|x|, 2^k-1]$, we know that
$\lambda_i$ is the blank letter.
Thus, it is enough to construct a DFA for the language 
\[L(\prod_{i \in [0, |x|-1]}[\overline{\Sigma}^*\lambda_i][\overline{\Sigma}^*\lambda_{|x|}]^*\overline{\Sigma}^*\#\Sigma^*),\]
where $\overline{\Sigma} = \Sigma \setminus (\Lambda \cup \{\#\})$.
This language has a DFA with $\Oh(|x|)$ states,
which can therefore be constructed in polynomial time.

\subparagraph{Verifying \ref{cond:turing_5}.}
Here is the first place where we use a DFA with parametric alphabet symbols instead of a standard DFA. We construct an instance $\mathcal A_2=(Q_2,\Sigma,q_0^2,T_2,F_2)$. Intuitively, the automaton $\Aa_v$ defined for a valuation $v \in \set{0,1}^\Sigma$ is responsible for checking condition \ref{cond:turing_5}, for the cell $\sum_{i \in [0, k-1]} v(a_i) \cdot 2^i$. Notice that several automata will be responsible for checking the same cell, and in fact, they will be the same. We first describe $\Aa_v$, for $v \in \set{0,1}^{\Sigma}$, and later they can be implicitly defined by the instance $\mathcal{A}_2$. 
Firstly, $\Aa_v$ immediately rejects words not satisfying conditions \ref{cond:turing_1} and \ref{cond:turing_2} using the previously constructed DFA for that. Further, from an initial state it verifies whether the next address is $\addr(j)$ where $j = \sum_{i \in [0, k-1]} v(a_i) \cdot 2^i$. This can be done by remembering $v(a_i)$, i.e. the next letter to be read, in the states while reading $b_i$. Additionally it verifies whether the current $\addr(j) = \addr(2^k-1)$. If the address of the currently processed cell does not match $\addr(j)$ it waits for $;$ to start verifying again. If it has positively verified that the currently processed cell had address $\addr(j)$, it verifies, unless $\addr(j) = \addr(2^k-1)$, whether the next encoded cell has address $\addr(j+1)$. This can be done by performing on-the-fly incrementation of $j$ while reading $a_1a_2\ldots a_{k-1}$. If the check succeeds on reading $;$ it comes back to the initial state. In the case when $\addr(j) = \addr(2^k-1)$ it verifies that the next letter is a $\#$ and then it goes to the initial state. Firstly, observe that if $w \in \bigcap_{v \in \set{0,1}^{\Sigma}} L(A_v)$ then, indeed, every infix $u$ of $w$ between the two consecutive letters $\#$ (or before the first $\#$) is of the form $\prod_{i \in [0, 2^k-1]} (\addr(i): \lambda_i;)$, for $\lambda_i \in \Gamma \cup \Gamma \times Q_L$, as by condition \ref{cond:turing_2} we know that it has form $u = \addr(0):\lambda_0; \prod_{j \in [1,n]}(\addr(i_j):\lambda_j;)$ and because $w \in \bigcap_{v \in \set{0,1}^{\Sigma}} L(A_v)$ we know that after the encoding of the cell $j$, an encoding of the cell $j+1$ needs to come immediately (or $\#$ if $j = 2^k-1)$. Furthermore, observe that $A_v$ can be constructed in polynomial time, and all $A_v$ have the same structure, except the transitions over $a_i$, for $i \in [0,k-1]$, when we have two options for the final state, depending on the value of $v(a_i)$. Thus, they can be implicitly defined by a DFA with parametric alphabet symbols $\mathcal A_2=(Q_2,\Sigma,q_0^2,T_2,F_2)$, which can be constructed in polynomial time.

\subparagraph{Verifying \ref{cond:turing_6}.}
To verify this condition, we construct an instance
$\mathcal A_3=(Q_3,\Sigma,q_0^3,T_3,F_3)$
of a DFA with parametric alphabet symbols.
We first describe the automaton
$(\mathcal A_3)_{\vec v}$ for a fixed valuation
$\vec v\in\set{0,1}^{\Sigma}$, and then explain
how all these automata can be represented by
a single polynomial-size instance $\mathcal A_3$. Fix a valuation $\vec v\in\set{0,1}^{\Sigma}$
and let
\[
j=\sum_{i=0}^{k-1}\vec v(a_i)\cdot 2^i.
\]
The automaton $(\mathcal A_3)_{\vec v}$
is responsible for checking that the content
of cell $j$ is correctly updated between
every two consecutive configurations.

Firstly, $\Aa_v$ immediately rejects words not satisfying conditions \ref{cond:turing_1} and \ref{cond:turing_2} using the previously constructed DFA for that. Furthermore, we observe that the content of cell $j$
in the next configuration depends only on
the contents of cells $j-1$, $j$, and $j+1$
in the current configuration.
To formalize this observation, we define
a partial function
\[
f:(\Lambda\cup\{\diamond\})\times
\Lambda\times(\Lambda\cup\{\diamond\})
\rightharpoonup\Lambda,
\]
where $\diamond$ is a fresh symbol representing
a cell outside the tape.
The function $f$ is determined by the transition
function $\mu$ of the Turing machine $M_L$.
It returns the content of the middle cell after
one transition of $M_L$, provided that the
three given cell contents are consistent with
such a transition.
In particular, $f$ accounts for writing a
new tape symbol, moving the head, and updating
the state of the machine.
If the local contents are inconsistent with
a transition of $M_L$, then $f$ is undefined.
Since $M_L$ is fixed, the function $f$
has constant size.

We now describe how $(\mathcal A_3)_{\vec v}$
recognizes the addresses of cells
$j-1$, $j$, and $j+1$.
Recall that every address has the form
\[
\addr(j)=
\prod_{i=0}^{k-1}a_i b_i,
\]
where $b_i\in\set{0,1}$ is the $i$th bit
of the binary representation of $j$.
When reading a letter $a_i$, the automaton
can access the parameter $\vec v(a_i)$.
It stores this bit in its finite control
and compares it with the following letter
$b_i\in\set{0,1}$. To recognize $\addr(j)$, it is enough
to check that $b_i=\vec v(a_i)$ for every
$i\in[0,k-1]$.
To recognize $\addr(j+1)$, the automaton
performs binary incrementation on the fly.
It maintains a carry bit, initially equal
to one. When processing the $i$th bit,
it computes
\[
b_i'=(\vec v(a_i)+c_i)\bmod 2,
\qquad
c_{i+1}=
\left\lfloor
\frac{\vec v(a_i)+c_i}{2}
\right\rfloor.
\]
It then checks whether the actual bit
$b_i$ equals $b_i'$.
Similarly, to recognize $\addr(j-1)$,
the automaton maintains a borrow bit,
initially equal to one, and computes
\[
b_i'=(\vec v(a_i)-c_i)\bmod 2,
\qquad
c_{i+1}=
\begin{cases}
1 & \text{if }\vec v(a_i)=0
       \text{ and }c_i=1,\\
0 & \text{otherwise}.
\end{cases}
\]
The automaton additionally checks whether
$j=0$ or $j=2^k-1$, so that nonexistent
neighboring cells are represented by
$\diamond$.
These checks can be performed simultaneously,
using a constant number of boolean flags.

While reading an encoded configuration,
the automaton compares the address of each
cell with $\addr(j-1)$, $\addr(j)$, and
$\addr(j+1)$.
Whenever one of these addresses matches,
it stores the corresponding letter from
$\Lambda$ in its state.
At the end of the configuration, it has
therefore stored a triple
\[
(\lambda_{j-1},\lambda_j,\lambda_{j+1}),
\]
where $\lambda_{j-1}=\diamond$ if $j=0$
and $\lambda_{j+1}=\diamond$ if
$j=2^k-1$.
The automaton also verifies that every
required cell has been encountered. For the first encoded configuration, the
automaton simply stores this triple.
For every subsequent configuration, it
reads the content $\lambda_j'$ of cell $j$
and verifies that
\[
\lambda_j'=
f(\lambda_{j-1},\lambda_j,\lambda_{j+1}).
\]
If the function $f$ is undefined, or the
equality does not hold, the automaton
rejects.
After completing this verification, it
replaces the previously stored triple
with the triple collected from the current
configuration and continues checking
the next configuration. Observe that this procedure checks all
consecutive pairs of configurations.
Moreover, since the function $f$ is
defined precisely according to the
transition function of $M_L$, the check
ensures that the content of cell $j$
is updated correctly.

We now argue that all automata
$(\mathcal A_3)_{\vec v}$ can be represented
by a single DFA with parametric alphabet
symbols of polynomial size.
The automaton needs to store only:
\begin{itemize}
    \item the current position in an address,
    which requires $\Oh(k)$ states;
    \item a constant number of comparison,
    carry, borrow, and boundary flags;
    \item the contents of cells
    $j-1$, $j$, and $j+1$ in the previous
    and current configurations;
    \item a constant number of flags
    describing the current phase
    of the verification.
\end{itemize}
Since $\Lambda$ depends only on the fixed
Turing machine $M_L$, the number of
possible stored triples is constant.
Consequently, the number of states is
polynomial in $k$, and hence in $|x|$.

Finally, observe that the transition
function depends on the valuation
$\vec v$ only when a letter $a_i$ is read.
At such a transition, the automaton
uses the value $\vec v(a_i)$ to update
the comparison flags and the carry
or borrow bits.
All other transitions are independent
of the valuation.
Thus, for every $a\in\Sigma$ and
$b\in\set{0,1}$, we can explicitly
define a map
$\tau_{a,b}:Q_3\to Q_3$ such that
the resulting automaton under valuation
$\vec v$ performs exactly the verification
described above.
Therefore, $\mathcal A_3$ can be
constructed in polynomial time.

To conclude, suppose that
\[
w\in\bigcap_{\vec v\in\set{0,1}^{\Sigma}}
L((\mathcal A_3)_{\vec v}).
\]
For every cell index
$j\in[0,2^k-1]$, there exists a valuation
$\vec v$ such that
\[
j=\sum_{i=0}^{k-1}\vec v(a_i)\cdot 2^i.
\]
Hence, the content of every cell is
correctly updated between every two
consecutive configurations.

\subparagraph{Wrapping up the construction.}
Having instances $\mathcal A_i=(Q_i,\Sigma,q_0^i,T_i,F_i)$, for $i \in [3]$, of DFAs with parametric alphabet symbols we are ready to construct the instance $\mathcal A = (Q, \Sigma, q_0, T, F)$. For this we use the following claim, which allows us to construct the instance $\mathcal A = (Q, \Sigma, q_0, T, F)$ recognising words which are recognised only by all $\mathcal A_i=(Q_i,\Sigma,q_0^i,T_i,F_i)$, for $i \in [3]$.
\begin{claim}
    Given two DFAs with parametric alphabet symbols $\Aa = (Q_A, \Sigma, q_0^A, T_A, F_A)$ and  $\Bb = (Q_B, \Sigma, q_0^B, T_B, F_B)$ one can construct in polynomial time a DFA with parametric alphabet symbols $\mathcal C = (Q_C, \Sigma, q_0^C, T_C, F_C)$ such that $\bigcap_{v \in \set{0,1}^{\Sigma}} (L(\Aa_v) \cap L(\Bb_v)) = \bigcap_{v \in \set{0,1}^\Sigma} L(\mathcal{C}_v)$.
\end{claim}
\begin{proof}
    We use standard product construction, i.e., we construct $\mathcal C$ as the product of $\Aa$ and $\Bb$.
    Let $Q_C = Q_A \times Q_B$, $q_0^C = (q_0^A,q_0^B)$,
    and $F_C = F_A \times F_B$.
    For every $a \in \Sigma$ and $b \in \set{0,1}$, we define
    $\tau_{a,b}^C : Q_C \to Q_C$ by
    \[
    \tau_{a,b}^C(q_A,q_B)
    =
    (\tau_{a,b}^A(q_A),\tau_{a,b}^B(q_B)).
    \]
    Observe that for every valuation
    $\vec{v} \in \set{0,1}^{\Sigma}$,
    the DFA $\mathcal C_{\vec{v}}$ is the product of
    $\Aa_{\vec{v}}$ and $\Bb_{\vec{v}}$.
    Consequently,
    \[
    L(\mathcal C_{\vec{v}})
    =
    L(\Aa_{\vec{v}}) \cap L(\Bb_{\vec{v}}).
    \]
    Therefore,
    \[
    \bigcap_{\vec{v} \in \set{0,1}^{\Sigma}}
    L(\mathcal C_{\vec{v}})
    =
    \bigcap_{\vec{v} \in \set{0,1}^{\Sigma}}
    \left(
    L(\Aa_{\vec{v}}) \cap L(\Bb_{\vec{v}})
    \right).
    \]
    Since $|Q_C| = |Q_A| \cdot |Q_B|$, the construction
    can be performed in polynomial time.
\end{proof}

\subparagraph{Correctness of the construction.}
Now we show that $w \in \bigcap_{v \in \set{0,1}^\Sigma} L(\Aa_v)$ if and only if $M_L$ accepts $x$ by a run $\rho = c_0 \reaches c_1 \reaches \ldots \reaches c_T$ such that $\enc(\rho) = w$.

Firstly, let $\rho$ be a run of $M_L$ accepting $x$. Observe that $\enc(\rho)$ satisfies conditions \ref{cond:turing_1}-\ref{cond:turing_6}. Hence, $\enc(\rho) \in \bigcap_{v \in \set{0,1}^\Sigma} L(\Aa_v)$.

For the other direction let $w \in \bigcap_{v \in \set{0,1}^\Sigma} L(\Aa_v)$. By conditions \ref{cond:turing_1} and \ref{cond:turing_5} we get that
\[w = \prod_{i \in [0, T]} u_i\#,\]
for $T \geq 0$, where 
\[u_i=\prod_{j \in [0, 2^k-1]} (\addr(j): \lambda_j;)\]
for $\lambda_j \in \Gamma \cup \Gamma \times Q_L$. Therefore, by condition \ref{cond:turing_3}, we get that $u_i$ encodes a configuration of the Turing machine $M_L$. Moreover, by condition \ref{cond:turing_4}, we get that $u_0$ encodes the initial configuration of $M_L$. For $i \in [0, T]$, let $c_i$ be the configuration encoded by $u_i$, i.e. $\enc(c_i) = u_i\#$. By condition \ref{cond:turing_6}, we get that $c_0 \reaches c_1 \reaches \ldots \reaches c_T$. Therefore to conclude the proof it is enough to show that $c_T$ is the accepting configuration, which follows from the condition \ref{cond:turing_3}. This finishes the proof. \end{appendixproof}

\section{Reduction to Synchronisation of DFAs with Parametric Transitions}
\label{sec:reductions}
In this section, we prove that synchronisation of DFAs with parametric transitions
is \expspace-hard. To this end, we give a polynomial-time reduction from intersection
non-emptiness for DFAs with parametric alphabet symbols, whose \expspace-hardness
was established in Theorem~\ref{thm:indexed}. 
Recall that synchronisation of DFAs with parametric transitions (\cref{def:dfa-with-parametric-transitions}) is the problem which given a modified DFA $\Aa$ without a specified starting state and with a partial transition function $\delta$ asks whether $\Sync(\Aa)$ is non-empty. Here, $\Sync(\Aa)$, denotes the set of words $w$ such that, for every starting state $q$ and for every completion $c$ of $\delta$, i.e. the partial transition function defined exactly when $\delta$ is not defined, the word $w$ leads to an accepting state in the DFA $\Bb_{c, q}$. The DFA $\Bb_{c,q}$ has the same states as $\Aa$, initial state $q$, and the transition function of $\Bb_{c,q}$ is equal to $\delta$ whenever it is defined and to $c$ otherwise.

\begin{theorem}\label{thm:reduction}
Intersection non-emptiness for DFAs with parametric alphabet symbols reduces
in polynomial time to synchronisation of DFAs with parametric transitions.\lipicsEnd
\end{theorem}
We use the following lemma to restrict $\Sync(\Aa)$ by intersecting it with a regular language, where $\Aa$ is a DFA with parametric transitions.
\begin{appendixlemmarep}\label{lem:compiler}
    Given a DFA with parametric transitions $\mathcal B$ and a DFA $D$
    over the same alphabet, one can construct, in polynomial time, a DFA $\mathcal C$
    with parametric transitions such that
    \[
     \Sync(\mathcal C)\ne\emptyset
     \quad\Longleftrightarrow\quad
     \Sync(\mathcal B)\cap L(D)\ne\emptyset.\lipicsEnd
    \] 
\end{appendixlemmarep} 
\marginpar{\raggedright\normalfont\scriptsize
    Proof in \cref{proof:compiler}.
}
\begin{appendixproof}
\label{proof:compiler}
Write $\mathcal B=(\Sigma,S,\delta_{\mathcal B},F_{\mathcal B})$ and
$D=(\Sigma,Q,q_0,\delta_D,F_D)$, assuming without loss of generality that
$S$ and $Q$ are disjoint. Introduce fresh states $b,g_D,e$ and letters $\rho,\ell$.
We construct $\mathcal C=(\Sigma',S',\delta_{\mathcal C},F')$, where
\[
 \Sigma'=\Sigma\disj\{\rho,\ell\},\qquad
 S'=S\disj\{b\}\disj Q\disj\{g_D,e\},
 \qquad F'=F_{\mathcal B}\cup\{b\}\cup F_D.
\]
Figure~\ref{fig:compiler} defines the transitions. On letters in $\Sigma$, we retain
the fixed transitions of $\mathcal B$ in $S$ and the transitions $\delta_D$ in $Q$.
The parametric transitions of $\mathcal B$ remain undefined; $(b,\ell)$ is the only
additional parametric transition. Each may be completed with any destination in $S'$.
\begin{figure}[htbp]
\centering
\begin{tikzpicture}[x=1cm,y=1cm,>=Stealth,
  state/.style={draw,thick,circle,fill=white,minimum size=8mm,inner sep=2pt},
  component/.style={draw,thick,ellipse,align=center},
  every node/.style={font=\small},
  every edge/.style={draw,->,semithick}]
  \node[component,fill=yellow!12,minimum width=3.0cm,minimum height=1.15cm]
    (S) at (1.7,.75) {$S$: original $\mathcal B$\\[-1pt]
      {\scriptsize $\Sigma$-transitions and holes}};
  \node[state,accepting,fill=yellow!12] (b) at (1.7,-1.05) {$b$};
  \node[draw=blue!65!black,densely dotted,rounded corners=2pt,
    inner sep=5pt,text=blue!65!black] (hole) at (4.05,-1.05) {$?$};
  \node[component,fill=green!9,minimum width=4.1cm,minimum height=1.6cm]
    (Q) at (9.05,.75) {};
  \node[font=\small] at (9.05,1.08) {$Q$: DFA $D$ on $\Sigma$};
  \node[draw,circle,fill=white,inner sep=1.5pt,font=\footnotesize]
    (q0) at (9.05,.45) {$q_0$};
  \node[state,fill=green!9] (g) at (7.05,-1.05) {$g_D$};
  \node[state,fill=green!9] (e) at (11.3,-1.05) {$e$};
  \path (S) edge node[right] {$\rho,\ell$} (b)
        (b) edge[loop left,looseness=5] node[left] {$\Sigma,\rho$} (b)
        (Q.south west) edge node[left] {$\rho$} (g.north)
        (Q.south east) edge node[right] {$\ell$} (e.north)
        (g) edge[loop left,looseness=5] node[left] {$\rho$} (g)
        (g.north east) edge node[above left,pos=.55] {$\ell$} (q0.south west)
        (g) edge node[above] {$\Sigma$} (e)
        (e) edge[bend left=32] node[below] {$\rho$} (g)
        (e) edge[loop right,looseness=5] node[right] {$\Sigma,\ell$} (e);
  \draw[->,densely dotted,thick,draw=blue!65!black]
    (b) -- node[above] {$\ell$} (hole);
\end{tikzpicture}
\caption{Arrows leaving $S$ or $Q$ apply to every state in that set.
The symbol $?$ marks a parametric transition.}
\label{fig:compiler}
\end{figure}
Call $S\cup\{b\}$ the main component and $Q\cup\{g_D,e\}$ the guard component.
The guard component is closed under all letters.

\textbf{Correctness.}
Suppose $y\in\Sync(\mathcal B)\cap L(D)$ and put $W=\rho\ell y$.
We claim $W^2\in\Sync(\mathcal C)$. Fix any completion of $\mathcal C$.
From every guard state, $W$ resets to $g_D$, enters $q_0$, and reads $y$,
ending in $F_D$. From every state in the main component, the first $\rho$ reaches $b$.
If the run enters the guard during the first $W$, the second $W$ therefore
finishes in $F_D$. Otherwise, its $y$-suffix either reaches $b$ and stays there,
or lies entirely in $S$. In the latter case, the parametric transition choices used by this
path extend to a completion of $\mathcal B$, so the endpoint lies in $F_{\mathcal B}$.
The second $W$ repeats this same main-component path, since it again starts
at $b$ after $\rho$ and the completion is fixed. Thus every run succeeds.

Conversely, suppose $x\in\Sync(\mathcal C)$. The run in the guard component from $e$ must end
in $F_D$. It can leave $e$ only via $\rho$; after the last $\rho$, it must read
$\ell$ and then only letters of $\Sigma$. Hence
\[
 x=u\rho\ell y,\qquad y\in\Sigma^*,\qquad \delta_D(q_0,y)\in F_D.
\]
Fix any completion $c$ of $\mathcal B$ and any $s\in S$. Extend $c$ to a completion of
$\mathcal C$ by choosing $(b,\ell)\mapsto s$, keeping every old parametric transition destination
inside $S$. Starting at $b$, the prefix $u$ stays in the main component,
the last $\rho\ell$ reaches $s$, and $y$ follows $c$.
Since $x$ succeeds, the run on $y$ ends in $F'\cap S=F_{\mathcal B}$.
As $c,s$ were arbitrary, $y\in\Sync(\mathcal B)\cap L(D)$.
\end{appendixproof}

\begin{proof}[Proof of Theorem~\ref{thm:reduction}]
Let $\Aa=(\Sigma,Q,q_0,T,F)$ be an arbitrary instance of the intersection \hbox{non-emptiness} for DFAs with parametric alphabet symbols.
Our goal is to construct a DFA with parametric transitions $\mathcal B$ such that $\Sync(\mathcal B) \neq  \emptyset \iff \bigcap_\vec{v} L(\mathcal \Aa_\vec{v}) \neq \emptyset $.
Fix $Q=\{q_1,\ldots,q_n\}$ and an order on $\Sigma$.
$\Bb$ will have exactly one parametric transition for each pair $(q,a)\in Q\times\Sigma$.
Intuitively, DFAs with parametric transitions allow more freedom than DFAs with
parametric alphabet symbols: each missing transition can be completed independently,
while the choice for a parametric alphabet symbol must be shared across all states.
The main challenge is to ensure that only completions respecting these shared choices
constrain the synchronising words.
I
Formally, we say that a completion $c$ is \emph{coherent} if, for each letter $a\in\Sigma$, there is a bit
$b\in\{0,1\}$, such that $c(q,a)=\tau_{a,b}(q)$, for every state $q\in Q$.
We will construct $\Bb$ in such a way that $\Bb$ is first forced to read a ``test prefix'' word that sends every incoherent completion to an accepting sink. 
Construct
$\mathcal B =(\sig,S,\delta',F')$ with
\(
 S=Q\disj\{t,f,g,\top\}, F'=F\cup\{\top\}.
\)
Here $t$ is the test state, $f$ records a failed comparison, and $g$ lets a
successful first test skip the second.
All auxiliary letters are fresh:
\(
 \sig=\Sigma\disj\{c_q,r_q:q\in Q\}
 \disj\{r_Q,\mathsf S,\mathsf H,\#\}.
\)
The only parametric transitions are precisely $Q\times\Sigma$.
The states $f,g$ loop on every original letter $a \in \Sigma$, call letter $c_q$,
and individual return letter $r_p$. The state $\top$ loops on every letter.

\begin{figure}[htbp]
\centering
\begin{tikzpicture}
  \node[state] (test) at (0,0) {$t$};
  \node[state] (q) at (2.4,0) {$q$};
  \node[state] (p) at (4.8,0) {$p$};
  \node[state,accepting] (top) at (7.8,0) {$\top$};
  \draw[transition] (test) edge node[above,scale=0.8] {$c_q$} (q);
  \draw[transition,densely dotted] (q) edge node[above,scale=0.8] {$a$} (p);
  \draw[transition] (p) edge[bend left=35] node[below,scale=0.8] {$r_p$} (test);
  \draw[transition] (top) edge[loop right,out=20,in=-20,distance=15]
    node[right,scale=0.8] {$\sig$} (top);
\end{tikzpicture}
\caption{A comparison $c_q\,a\,r_p$.
The call takes the test state $t$ to $q$. The dotted arrow shows the case where
the parametric $a$-transition reaches $p$, so $r_p$ returns to $t$.
The accepting sink $\top$ loops on all letters.}
\label{fig:comparison}
\end{figure}
For $x,p,q\in Q$ and $u\in S$, define
\[
 \delta'(t,c_q)=q,\qquad
 \delta'(x,r_p)=
 \begin{cases}t,&x=p,\\ f,&x\ne p,\end{cases}
 \qquad
 \delta'(u,r_Q)=
 \begin{cases}t,&u\in Q,\\ \top,&u\notin Q.\end{cases}
\]
Figure~\ref{fig:comparison} shows a successful comparison.
A wrong destination records failure in $f$.
The letter $r_Q$ returns states in $Q$ to $t$ and sends all other states to $\top$.\\
The separator letter satisfies
$\delta'(t,\mathsf S)=g$,
$\delta'(f,\mathsf S)=t$, and $\delta'(g,\mathsf S)=\top$.
The finish letter satisfies
$\delta'(t,\mathsf H)=\delta'(g,\mathsf H)=t$.
The starting symbol satisfies $\delta'(t,\#)=q_0$.
All remaining transitions lead to $\top$.
We first check the destinations of all parametric transitions with the following prefix:
\(
 \mathsf{Dom}=\prod_{a\in\Sigma}\prod_{q\in Q}c_q\,a\,r_Q.
\)\\
For every completion $c$ of $\mathcal B$, reading $\mathsf{Dom}$ from $t$ returns to $t$
exactly when every parametric transition leads to $Q$. Formally,
\begin{equation}\label{eq:domain-check}
 \delta_c(t,\mathsf{Dom})=
 \begin{cases}
  t,&\text{if }c(q,a)\in Q\text{ for all }(q,a)\in Q\times\Sigma,\\
  \top,&\text{otherwise.}
 \end{cases}
\end{equation}
Next, for each $a\in\Sigma$ and $b\in\{0,1\}$, define the transition table test
\[
 Test_{a,b}=\prod_{q\in Q}c_q\,a\,r_{\tau_{a,b}(q)}.
\]
The product follows the fixed order on $Q$.
Fix a completion $c$ that passes the domain check, i.e., $\delta_c(t, \mathsf{Dom}) = t$.
Starting at $t$, each factor $c_q\,a\,r_{\tau_{a,b}(q)}$ checks whether
$c(q,a)=\tau_{a,b}(q)$: a successful comparison returns to $t$, while a mismatch
leads to $f$, where the run remains for the rest of the test.
Thus, reading $Test_{a,b}$ from $t$ returns to $t$ if the completed $a$-transitions
agree with $\tau_{a,b}$ on every state in $Q$, and ends at $f$ otherwise.
For each $a\in\Sigma$, combine the two tests into the word
\( \mathbf{
 C_a=Test_{a,0}\,\mathsf S\,Test_{a,1}\,\mathsf H}.
\)
If $Test_{a,0}$ succeeds, the separator $\mathsf S$ sends the run from $t$ to $g$,
where it remains while reading $Test_{a,1}$.
If the first test fails, $\mathsf S$ instead sends the run from $f$ back to $t$
to perform $Test_{a,1}$.
Finally, $\mathsf H$ sends $t$ and $g$ to $t$, and $f$ to $\top$.
Thus, for every completion that passes the domain check,
\begin{equation}\label{eq:coherent on letter}
 \delta_c(t,C_a)
 =\begin{cases}
    t,&c(\cdot,a)\in\{\tau_{a,0},\tau_{a,1}\},\\
    \top,&\text{otherwise}.
  \end{cases}
\end{equation}
Define the full test prefix and the regular language by
\begin{equation}\label{eq:syntax}
 \Test=r_Q\,\mathsf{Dom}\,\prod_{a\in\Sigma}C_a,
 \qquad R=\Test\,\#\,\Sigma^*.
\end{equation}

\begin{claim}\label{clm:simulation}
For every $w\in\Sigma^*$,
\begin{equation*}
 w\in\bigcap_{\vec{v} \in \set{0, 1}^{\Sigma}}L(\Aa_{\vec{v}})
 \quad\Longleftrightarrow\quad 
 \Test\#w\in\Sync(\mathcal B)\cap R.\lipicsEnd
\end{equation*}
\end{claim}

\begin{proof}
Suppose $w$ is accepted by every $\Aa_{\vec{v}}$.
Fix a completion $c$ and a starting state $s$.
If $s\notin Q$, $r_Q$ sends the run to $\top$, where it stays;
otherwise $r_Q$ sends it to $t$.
If any parametric transition leads outside $Q$, $\mathsf{Dom}$ sends the run
to the accepting sink $\top$ by~\eqref{eq:domain-check}.
Otherwise, if $c(\cdot,a)\notin\{\tau_{a,0},\tau_{a,1}\}$ for some $a\in\Sigma$,
the corresponding test word $C_a$ sends the run to $\top$ by~\eqref{eq:coherent on letter}.
Otherwise $c(q,a)=\tau_{a,\vec{v}[a]}(q)$ for some valuation $\vec{v}$.
The test prefix ends at $t$, the symbol $\#$ enters $q_0$, and the suffix
$w$ follows $\Aa_{\vec{v}}$, ending in $F$.
Thus $\Test\#w\in\Sync(\mathcal B)\cap R$.\\
Conversely, suppose $\Test\#w\in\Sync(\mathcal B)\cap R$.
Fix any valuation $\vec{v}$ and complete every parametric transition by
$c_{\vec{v}}(q,a)=\tau_{a,\vec{v}[a]}(q)$.
Starting at $q_0$, the initial $r_Q$ reaches $t$, all domain and column checks pass,
and $\Test\#$ reaches $q_0$.
Therefore $\delta_{c_{\vec{v}}}(Test\#w)= T_{\vec{v}}(q_0,w)\in Q$.
Since the word $\Test\#w$ is accepted, $T_{\vec{v}}(q_0,w)$ belongs to $F'\cap Q=F$.
As $\vec{v}$ was arbitrary, $w\in\bigcap_{\vec{v} \in \set{0, 1}^{\Sigma}}L(\Aa_{\vec{v}})$.
\end{proof}
\textbf{Conclusion.}
Note that the regular language $R$ is accepted by a DFA $D_R$ with $O(|\Sigma|^2|Q|)$ states.
Apply Lemma~\ref{lem:compiler} to $\mathcal B$ and $D_R$, obtaining an instance $\mathcal C$. Since every word of $R$ has the form $\Test\#w$,
Claim~\ref{clm:simulation} yields
\[
 \Sync(\mathcal C)\ne\emptyset
 \quad\Longleftrightarrow\quad
 \Sync(\mathcal B)\cap R\ne\emptyset
 \quad\Longleftrightarrow\quad
 \bigcap_{\vec{v} \in \set{0, 1}^{\Sigma}}L(\Aa_{\vec{v}})\ne\emptyset.
\]
\end{proof}

\section{Reduction to Prime-DFA}
\label{sec:reductionToPrimeDFA}
Finally, we present the reduction that yields \class{EXPSPACE}-hardness of~\probPrimeDFA{}: synchronisation of DFAs with parametric transitions polynomial time reduces to \probPrimeDFA{}.

\begin{theorem}
	\label{the:primeDFAExpSpaceHard}
	\probPrimeDFA{} is \expspace-hard.\lipicsEnd
\end{theorem}

This section is split into three parts one for the construction of a DFA from an arbitrary DFA with parametric transitions, and two for correctness of the reduction.
In~\cref{subsec:AMConstruction}, given an arbitrary DFA with parametric transition $\mathcal{M}$, we construction of $\AM$ for which $\AM$ is prime if any only if $\Sync{\mathcal{M}} \neq \emptyset$.
\cref{subsec:AMCompositeIfEmpty} contains the first part of correctness, here we prove that if $\mathcal{M}$ cannot be synchronised ($\Sync{\mathcal{M}} = \emptyset$), then $\AM$ is composite.
Finally, in~\cref{subsec:AMPrimeIfNonempty}, we prove the other direction: if $\AM$ is composite, then we can find a word that is rejected by $\mathcal{M}$ with any completion and starting from any state. 

\subsection{Construction of $\mathcal{A}_\mathcal{M}$}
\label{subsec:AMConstruction}
As outlined above, we reduce synchronisation of DFAs with parametric transitions to \probPrimeDFA{}.
For the remainder of \cref{sec:reductionToPrimeDFA}, we fix our attention on an arbitrary instance of synchronisation of DFAs with parametric transitions: $\mathcal{M} = (R, \Pi, \tau, T)$.
Fix $R = (r_1, \dots, r_n)$.

\begin{definition} 
	\label{def:AM}
	We define the DFA $\mathcal{A}_\mathcal{M} = (Q, \Sigma, f, \delta, F)$ where $Q = R \disj \{f,g,h, \top, \bot\}$, $\Sigma = \Pi \disj \{\tA,\tB\}$, and $F = Q \setminus \{\bot\}$. The states $\top$ and $\bot$ are accepting and rejecting sinks, respectively.
    The remaining transitions are given below, with $i \in \{1,\dots,n\}$:
	\begin{center}
		\renewcommand{\arraystretch}{1.25}
		\begin{tabular}{c|ccc}
			& $\pi \in \Pi$ & $\tA$ & $\tB$\\\hline
			$f$ & $\bot$ & $r_1$ & $g$\\
			$r_i$ & $\tau(r_i,\pi)$ if $\tau(r_i,\pi)$ defined, & $r_{i+1}$ if $i < n$, & $\top$ if $r_i \in T$, \\[-1mm]
            & $\bot$ if $\tau(r_i,\pi)$ undefined & $f$ if $i = n$ & $h$ if $r_i \notin T$\\
			$g$ & $g$ & $\bot$ & $h$\\
			$h$ & $\top$ & $\top$ & $\bot$
		\end{tabular}
	\end{center}
    \lipicsEnd
\end{definition}

\begin{figure}[t]
	\centering
%
%
%
\begin{tikzpicture}[
    lbl/.style  = {font=\small},
    note/.style = {font=\footnotesize, align=left},
    botcopy/.style = {state, inner sep = 0pt, scale = 0.6, fill = red!20},
  ]
  \node[state] (f)  at (0, 0)   {$f$};
  \node[state] (r1) at (1.7, 0) {$r_1$};
  \node[state] (r2) at (3.0, 0) {$r_2$};
  \node        (rd) at (4.05, 0) {$\cdots$};
  \node[state] (rn) at (5.1, 0) {$r_n$};
  \node[state, fill = green!20] (top) at (7.4, 0)    {$\top$};
  \node[state]                  (g)   at (0, -2.7)   {$g$};
  \node[state]                  (h)   at (7.4, -2.7) {$h$};
  \node[state, fill = red!20]   (bot) at (9.4, -2.7) {$\bot$};

  \node[font = \footnotesize, anchor = north] (tau) at (3.4, -0.5)
    {$\Pi$-transitions given by $\tau$};
  \begin{scope}[on background layer]
    \node[draw = gray!70, fill = gray!10, rounded corners = 6pt,
          inner sep = 4pt, fit = (r1) (rn) (tau)] (M) {};
  \end{scope}
  \node[font = \small, anchor = south east] at (M.north east) {$\mathcal{M}$};

  \node[botcopy] (botf) at (-1.0, -1.25) {\LARGE$\bot$};
  \node[botcopy] (botM) at (2.25, -2.05)   {\LARGE$\bot$};
  \node[botcopy] (botg) at (0, -3.95)    {\LARGE$\bot$};

  \draw[transition] (-1, 0) -- (f);

  \draw[transition] (f)  -- node[above, lbl] {$\tA$} (r1);
  \draw[transition] (r1) -- node[above, lbl] {$\tA$} (r2);
  \draw[transition] (r2) -- node[above, lbl] {$\tA$} (rd);
  \draw[transition] (rd) -- node[above, lbl] {$\tA$} (rn);
  \draw[transition] (rn) to[out = 110, in = 70, looseness = 0.6]
    node[above, lbl] {$\tA$} (f);

  \draw[transition] (M.east |- top) -- node[above, note] {$\tB,\ r_i\in T$} (top);
  \draw[transition] (M.south -| rn) -- node[below, sloped, note, pos = 0.45]
    {$\tB,\ r_i\notin T$} (h);
  \draw[transition] (M.south -| botM) -- node[right, note]
    {$\pi$ with $\tau(r_i,\pi)$\\undefined} (botM);

  \draw[transition] (f) -- node[left, lbl] {$\tB$} (g);
  \draw[transition] (g) -- node[below, lbl] {$\tB$} (h);
  \draw[transition] (h) -- node[below, lbl] {$\tB$} (bot);

  \draw[transition] (f) -- node[above left, lbl] {$\Pi$} (botf);
  \draw[transition] (g) edge[loop left, out = 170, in = 190, distance = 15]
    node[left, lbl] {$\Pi$} (g);
  \draw[transition] (g) -- node[right, lbl] {$\tA$} (botg);
  \draw[transition] (h) -- node[right, lbl] {$\Pi, \tA$} (top);

  \draw[transition] (top) edge[loop right, out = 10, in = -10, distance = 15]
    node[right, lbl] {$\Sigma$} (top);
  \draw[transition] (bot) edge[loop below, out = -80, in = -100, distance = 15]
    node[below, lbl] {$\Sigma$} (bot);
\end{tikzpicture}
	\caption{The DFA $\AM$ of \cref{def:AM}. The rejecting sink $\bot$ is
		shaded red; all other states are accepting. Besides its full-size
		node at the end of $f \to g \to h \to \bot$, the sink state $\bot$ is drawn as small copies (to keep the drawing clear). 
        The light gray box contains the states
		$R = \{r_1, \dots, r_n\}$ of $\mathcal{M}$, whose $\Pi$-transitions are
		those of $\tau$. Arrows leaving the box apply to the indicated states
		of $R$: on $\tB$, the states in $T$ transition to $\top$ and the states in
		$R \setminus T$ transition to $h$, and every $\Pi$-transition that is not defined by
		$\tau$ leads to $\bot$.
	}
	\label{fig:AM}
\end{figure}

See~\cref{fig:AM} for a drawing of the DFA $\AM$.
In the following lemma, we make some preliminary observations about $\mathcal{A}_\mathcal{M}$.
Recall, from~\cref{sec:dfa-decompositions}, that a minimal safety DFA have the following two properties: (1) every state is reachable, and (2) for every rejecting state~$q$, there does not exist a word that reaches an accepting state from $q$.

\begin{appendixlemmarep} 
	\label{lem:AMMinSafeSink}
	The DFA $\mathcal{A}_\mathcal{M}$ is a minimal safety DFA with an accepting sink. \lipicsEnd
\end{appendixlemmarep}
\marginpar{\raggedright\normalfont\scriptsize
    Proof in \cref{proof:AMMinSafeSink}.
}
\begin{appendixproof}
    \label{proof:AMMinSafeSink}
	We start by proving the minimality of $\mathcal{A}_\mathcal{M}$.
	It can be easily verified that every state of $\mathcal{A}_\mathcal{M}$ is reachable. Thus, we only have to argue that every two distinct states are distinguishable.
	Here, note that both sinks are reachable from every non-sink.
	Using this, to distinguish two states $q, q' \in Q, q \neq q'$, it suffices to find a word $w \in \Sigma^*$ with $\delta(q,w) \neq \delta(q',w)$ and $\delta(q,w) \in \{\top,\bot\}$.
	If $\delta(q,w) = \bot \neq \delta(q',w)$, then $\delta(q,w)$ is rejecting and $\delta(q',w)$ is accepting, meaning that $w$ distinguishes $q$ and~$q'$.
    Otherwise, if $\delta(q,w) = \top \neq \delta(q',w)$, then there is a word $w' \in \Sigma^*$ so that $\delta(q',ww') = \bot$ while $\delta(q,ww') = \top$, meaning that $ww'$ distinguishes $q$ and $q'$. 
    We use this observation to distinguish the states of $\mathcal{A}_\mathcal{M}$:
	\begin{itemize}
		\item States $\top, \bot$: Each sink is distinguishable from every other state using the above observation. Thus, in the sequel, we only have to argue that pairs of non-sinks are distinguishable.
		\item State $f$: Note that $\delta(f,\tB \tB) = h \notin \{\top,\bot\}$ while $\delta(q, \tB \tB) \in \{\top,\bot\}$ for every other state $q \in Q \setminus \{f,\top,\bot\}$. Thus, $\tB \tB$ (potentially lengthened by fitting suffixes) distinguishes $f$ from every other non-sink.
		\item State $g$: We have $\delta(g,\tA) = \bot$ while $\delta(q,\tA) \neq \bot$ for every other state $q \in Q \setminus \{g,\top,\bot\}$. Thus, $\tA$ distinguishes $g$ from every other non-sink.
		\item State $h$: We have $\delta(h,\tB) = \bot$ while $\delta(q,\tB) \neq \bot$ for every other state $q \in Q \setminus \{h,\top,\bot\}$. Thus, $\tB$ distinguishes $h$ from every other non-sink.
		\item State $r_i$ for $i \in \{1,\dots,n\}$: We have already distinguished $r_i$ from $f$, $g$, $h$, $\top$, and~$\bot$, meaning that we only have to distinguish it from the other $R$-states. Let $j \in \{1,\dots,n\}$ with $i \neq j$. Then we have $\delta(r_i, \tA^{n+1-i}) = f \neq \delta(r_j, \tA^{n+1-i})$ and therefore $\delta(r_i, \tA^{n+1-i} \tB \tB) = h \notin \{\top,\bot\}$ while $\delta(r_j, \tA^{n+1-i} \tB \tB) \in \{\top,\bot\}$. Thus, $\tA^{n+1-i} \tB \tB$ (potentially lengthened by fitting suffixes) distinguishes $r_i$ from every other $R$-state.
	\end{itemize}
	To summarize, every state of $\mathcal{A}_\mathcal{M}$ is reachable and every two distinct states of $\mathcal{A}_\mathcal{M}$ are distinguishable. Thus, $\mathcal{A}_\mathcal{M}$ is minimal.

	To conclude the proof, observe that $\mathcal{A}_\mathcal{M}$ is clearly a safety DFA: it only possesses  rejecting state is the rejecting sink~$\bot$.
    Finally, notice that $\AM$ has a (reachable) accepting sink:~$\top$.
\end{appendixproof}

This immediately implies the following structural lemma about ``useful'' candidate factors: given that $\AM$ is a minimal safety DFA, for every candidate $\Bb \in \opDecompSet{\AM}$, there exists another candidate factor $\Bb' \in \opDecompSet{\AM}$ with an accepting sink that satisfies $\opLang{\Bb'} \subseteq \opLang{\Bb}$. 
This means that any decomposition of $\AM$ need only comprise of minimal safety DFAs with accepting sinks. 
We exploit~\cref{lem:AMDecompSafetyWithSink} later in~\cref{subsec:AMPrimeIfNonempty}

\begin{lemma}[{\cite[Lemmas A.10 and A.11]{Spenner26}}] 
	\label{lem:AMDecompSafetyWithSink}
	Let $\mathcal{B} \in \opDecompSet{\mathcal{A}_\mathcal{M}}$. 
    Then there is a DFA $\mathcal{B}' \in \opDecompSet{\mathcal{A}_\mathcal{M}}$ with $\opLang{\mathcal{B}'} \subseteq \opLang{\mathcal{B}}$ so that $\mathcal{B}'$ is a minimal safety DFA with an accepting sink. \lipicsEnd
\end{lemma}
%

Note that $\mathcal{A}_\mathcal{M}$ is composite if and only if, for every $w \notin \opLang{\mathcal{A}_\mathcal{M}}$, there is a candidate factor $\mathcal{B} \in \opDecompSet{\mathcal{A}_\mathcal{M}}$ with $w \notin \opLang{\mathcal{B}}$. 
Indeed, if such a $\mathcal{B} \in \opDecompSet{\mathcal{A}_\mathcal{M}}$ exists for every $w \notin \opLang{\mathcal{A}_\mathcal{M}}$, then the collection of these candidate factors $\mathcal{B}$ yields a decomposition of $\mathcal{A}_\mathcal{M}$ (with $\statesize{\Bb} < \opInd{\AM}$, the collection is finite up to isomorphism). For our subsequent argumentation, it is therefore helpful to identify the types of words rejected by $\mathcal{A}_\mathcal{M}$.

Given that $\mathcal{A}_\mathcal{M}$ is a safety DFA, it can only reject words by reaching $\bot$. 
There are five ways to reach $\bot$ in $\mathcal{A}_\mathcal{M}$.

\begin{enumerate}[(1)]
	\item By reading a letter $\pi \in \Pi$ in $f$, thereby skipping states $g$ and~$h$.
	\item By reading a letter $\pi \in \Pi$ in a state $r \in R$ with $\tau(r,\pi)$ undefined, also skipping states~$g$ and~$h$.
	\item By reading $\tB \tB$ in a state $r \in R \setminus T$, thereby skipping~$g$ and going through $h$ to $\bot$.
	\item By transitioning from $f$ to $g$ and then reading $\tA$ in $g$, thereby skipping~$h$.
	\item By transitioning from $f$ to $g$ to $h$, and then reading $\tB$ in $h$.
\end{enumerate}

The following lemma formalises these these observations about the types of words $\AM$ rejects. 

\begin{lemma} 
	\label{lem:AMRejWords}
	Let $w \in \Sigma^*$ with $w \notin \opLang{\mathcal{A}_\mathcal{M}}$. Then $\delta(f, w) = \bot$ and exactly one of the following assertions holds:
	\begin{romanenumerate}		
		\item\label{item:AMRejWords:initial} $w = w_1 \pi w_2$ with $w_1 \in (\Sigma \setminus \{\tB\})^*$, $\pi \in \Pi$, $w_2 \in \Sigma^*$ so that $\delta(f, w_1) = f$. Then we have $f \xrightarrow{w_1} f \xrightarrow{\pi} \bot \xrightarrow{w_2} \bot$.
		\item\label{item:AMRejWords:undefined} $w = w_1 \pi w_2$ with $w_1 \in (\Sigma \setminus \{\tB\})^*$, $\pi \in \Pi$, $w_2 \in \Sigma^*$ so that $\delta(f, w_1) = r \in R$ with $\tau(r,\pi)$ undefined. Then we have $f \xrightarrow{w_1} r \in R \ (\tau(r,\pi) \text{ undef.}) \xrightarrow{\pi} \bot \xrightarrow{w_2} \bot$.
		\item\label{item:AMRejWords:nontarget} $w = w_1 \tB \tB w_2$ with $w_1 \in (\Sigma \setminus \{\tB\})^*$, $w_2 \in \Sigma^*$ so that $\delta(f, w_1) \in R \setminus T$. Then we have $f \xrightarrow{w_1} r \in R \setminus T \xrightarrow{\tB} h \xrightarrow{\tB} \bot \xrightarrow{w_2} \bot$.
		\item\label{item:AMRejWords:alpha} $w = w_1 \tB x \tA w_2$ with $w_1 \in (\Sigma \setminus \{\tB\})^*$, $x \in \Pi^*$, $w_2 \in \Sigma^*$ so that $\delta(f, w_1) = f$. Then we have $f \xrightarrow{w_1} f \xrightarrow{\tB} g \xrightarrow{x} g \xrightarrow{\tA} \bot \xrightarrow{w_2} \bot$.
		\item\label{item:AMRejWords:difficult} $w = w_1 \tB x \tB \tB w_2$ with $w_1 \in (\Sigma \setminus \{\tB\})^*$, $x \in \Pi^*$, $w_2 \in \Sigma^*$ so that $\delta(f, w_1) = f$. Then we have $f \xrightarrow{w_1} f \xrightarrow{\tB} g \xrightarrow{x} g \xrightarrow{\tB} h \xrightarrow{\tB} \bot \xrightarrow{w_2} \bot$.\lipicsEnd
	\end{romanenumerate}
\end{lemma}

The words that fall under Assertion~\hyperref[item:AMRejWords:difficult]{(v)} will be central for the proof; their non-membership is difficult to handle.
Therefore, for the remainder of \cref{sec:reductionToPrimeDFA}, let $\opDiffWords{\mathcal{A}_\mathcal{M}}$ be the set of these difficult words, that is:
\begin{equation*}
    \opDiffWords{\mathcal{A}_\mathcal{M}} \coloneqq \{w_1 \tB x \tB \tB w_2 \mid w_1 \in (\Sigma \setminus \{\tB\})^*, x \in \Pi^*, w_2 \in \Sigma^*, \delta(f, w_1) = f\}.
\end{equation*}

\subsection{If $\mathcal{M}$ Cannot be Synchronised then $\mathcal{A}_\mathcal{M}$ is Composite}
\label{subsec:AMCompositeIfEmpty}

Towards decomposing $\mathcal{A}_\mathcal{M}$, we introduce a single DFA $\Ah$ and a family of DFAs $\Arc$, indexed by the choices for starting states $r \in R$ and completions $\symCom$ of the transition function $\tau$ of $\mathcal{M}$.
Together, $\Ah$ and all $\Arc$ will suffice to decompose $\mathcal{A}_\mathcal{M}$ if $\Sync(\mathcal{M}) = \emptyset$. 
As each of these DFAs stems from minor alterations of $\mathcal{A}_\mathcal{M}$ itself, we omit a formal definition and simply outline their constructions.
\begin{itemize}
	\item The DFA $\mathcal{A}_h = (Q_h, \Sigma, f, \delta_h, F_h)$ is constructed by copying $\mathcal{A}_\mathcal{M}$, deleting the state $h$, and redirecting every transition that lead to $h$ to $\top$.
	\item For every $r \in R$ and a completion $\symCom$ of $\tau$, the DFA $\mathcal{A}_{r,\symCom} = (Q_{r,\symCom}, \Sigma, f, \delta_{r,\symCom}, F_{r,\symCom})$ is constructed by copying $\mathcal{A}_\mathcal{M}$, deleting the state $g$, redirecting $f \xrightarrow{\tB} g$ to $f \xrightarrow{\tB} r$, and using the completed transition function $\tau_\symCom$ for $\Pi$-transitions from $R$-states, meaning $\delta_{r,\symCom}(r_i,\pi) = \tau_\symCom(r_i,\pi)$ for all $r_i \in R, \pi \in \Pi$.
\end{itemize}

First, we prove that it is permissible to use the newly defined DFAs to decompose $\mathcal{A}_\mathcal{M}$.

\begin{lemma} 
	\label{lem:AMDecompDFAs}
	The following assertions hold:
	\begin{romanenumerate}
		\item\label{item:AMDecompDFAs:h} $\mathcal{A}_h \in \opDecompSet{\mathcal{A}_\mathcal{M}}$.
		\item\label{item:AMDecompDFAs:rc} $\mathcal{A}_{r,\symCom} \in \opDecompSet{\mathcal{A}_\mathcal{M}}$ holds for every $r \in R$ and every completion $\symCom$ of $\tau$. \lipicsEnd
	\end{romanenumerate}
\end{lemma}

\begin{proof}
	We begin with Assertion \hyperref[item:AMDecompDFAs:h]{(i)}. We have $|\mathcal{A}_h| = |\mathcal{A}_\mathcal{M}| - 1 < |\mathcal{A}_\mathcal{M}|$. Thus, $\mathcal{A}_h$ is sufficiently small. Further, note that, on every word in $\Sigma^*$, the DFA $\mathcal{A}_h$ replicates the run of $\mathcal{A}_\mathcal{M}$ as long as $\mathcal{A}_\mathcal{M}$ does not enter $h$, and defaults into $\top$ as soon as $\mathcal{A}_\mathcal{M}$ enters $h$. This immediately implies $\opLang{\mathcal{A}_\mathcal{M}} \subseteq \opLang{\mathcal{A}_h}$. The proof of Assertion \hyperref[item:AMDecompDFAs:h]{(i)} is complete.
	
	Next, we consider Assertion \hyperref[item:AMDecompDFAs:rc]{(ii)}. Let $r \in R$ and let $\symCom$ be a completion of $\tau$. Again, we have $|\mathcal{A}_{r,\symCom}| = |\mathcal{A}_\mathcal{M}| - 1 < |\mathcal{A}_\mathcal{M}|$, meaning that $\mathcal{A}_{r,\symCom}$ is sufficiently small. To prove $\opLang{\mathcal{A}_\mathcal{M}} \subseteq \opLang{\mathcal{A}_{r,\symCom}}$, let $w \notin \opLang{\mathcal{A}_{r,\symCom}}$. As both $\mathcal{A}_\mathcal{M}$ and $\mathcal{A}_{r,\symCom}$ are safety DFAs, it is sufficient to consider the case that $\mathcal{A}_{r,\symCom}$ enters $\bot$ only on the last letter of $w$ and to prove $w \notin \opLang{\mathcal{A}_\mathcal{M}}$.
	
	In the following, we will make assumptions regarding the structure of $w$ and argue in each case that $w \notin \opLang{\AM}$ holds.
	
	First, assume that $w$ contains no $\tB$. Then we clearly have $w = w_1 \pi$ with $w_1 \in (\Sigma \setminus \{\tB\})^*$ so that $\delta_{r,\symCom}(f, w_1) = f$, as the $\Pi$-transition from $f$ is the only way to enter $\bot$ without reading $\tB$. 
    Note that, as long as $\Arc$ uses no $\Pi$-transition undefined in $\mathcal{M}$, the runs of $\Arc$ and $\AM$ on $w_1$ are identical. Therefore, if $\Arc$ uses no such transition, we immediately get $w \notin \opLang{\AM}$; and if $\Arc$ uses such a transition, then the runs on $w_1$ are identical up to the first time this happens, at which point $\mathcal{A}_\mathcal{M}$ enters $\bot$, also implying $w \notin \opLang{\mathcal{A}_\mathcal{M}}$. In total, $w \notin \opLang{\AM}$ if $w$ contains no $\tB$. Thus, for the remainder of the proof, we can assume that $w$ contains at least one $\tB$, meaning $w = w_1 \tB w_2$ for $w_1 \in (\Sigma \setminus \{\tB\})^*$ and $w_2 \in \Sigma^*$.
	
	Similarly to above, note that the runs of $\Arc$ and $\AM$ on $w_1$ are identical as long as $\Arc$ does not use a $\Pi$-transition undefined in $\mathcal{M}$. And the first time this happens (if it happens at all), $\AM$ immediately enters $\bot$. Therefore, $w \notin \opLang{\AM}$ if $\Arc$ uses a $\Pi$-transition undefined in $\mathcal{M}$ while reading $w_1$. Thus, for the remainder of the proof, we can assume that $\Arc$ uses no $\Pi$-transition undefined in $\mathcal{M}$ while reading $w_1$, meaning that $\delta_{r,\symCom}(f,w_1) = \delta(f,w_1) \in \{f\} \cup R$.
	
	Next, assume that $\delta_{r,\symCom}(f,w_1) \neq f$, meaning $\delta_{r,\symCom}(f,w_1) \in R$. Clearly, this implies $\delta_{r,\symCom}(f,w_1) \notin T$, as $\Arc$ enters $\top$ when reading $\tB$ in a state in $T$. Then we have $\delta_{r,\symCom}(f,w_1 \tB) = h = \delta(f,w_1 \tB)$, which forces $w_2 = \tB$. With $\delta(f,w_1 \tB) = h$, we then have $\delta(f,w) = \delta(f,w_1 \tB \tB) = \delta(h,\tB) = \bot$. Therefore, $w \notin \opLang{\AM}$ if $\delta_{r,\symCom}(f,w_1) \neq f$. Thus, for the remainder of the proof, we can assume $\delta_{r,\symCom}(f,w_1) = f$, implying $\delta_{r,\symCom}(f,w_1 \tB) = r$ and $\delta(f,w_1 \tB) = g$.
	
	Note that the suffix $w_2 \in \Sigma^*$ of $w = w_1 \tB w_2$ has to contain an $\tA$ or a $\tB$, as $\Arc$ would otherwise stay in the $R$-states and never enter $\bot$. Now assume that, in $w_2$, an $\tA$ appears before the first $\tB$ appears. Then $\AM$ stays in $g$ while reading the letters of $w_2$ before the first $\tA$ and then enters $\bot$. Therefore, $w \notin \opLang{\AM}$ if, in $w_2$, an $\tA$ appears before the first $\tB$ appears. Thus, for the remainder of the proof, we can assume that $w_2 = x \tB y$ with $x \in \Pi^*$ and $y \in \Sigma^*$.
	
	Next, note that, with $\delta_{r,\symCom}(f,w_1 \tB) = r$, we have $\delta_{r,\symCom}(f,w_1 \tB x) = r_k$ for some $r_k \in R$. As $\delta_{r,\symCom}(r_i, \tB) = \top$ for all $r_i \in T$, it has to hold that $r_k \notin T$. This then implies  $\delta_{r,\symCom}(f,w_1 \tB x \tB) =  \delta_{r,\symCom}(r_k,\tB) = h$ and forces $y = \tB$ for the suffix $y$ of $w_2 = x \tB y$, meaning $w_2 = x \tB y = x \tB \tB$ and thus $w = w_1 \tB w_2 = w_1 \tB x \tB \tB$. And with $\delta(f,w_1 \tB) = g$, we then have $\delta(f,w_1 \tB x \tB \tB) = \delta(g,x \tB \tB) = \delta(g,\tB \tB) = \delta(h, \tB) = \bot$, implying $w \notin \opLang{\AM}$.
	
	In total, we have $w \notin \opLang{\AM}$, independent of the structure of $w$. This immediately implies $\opLang{\mathcal{A}_\mathcal{M}} \subseteq \opLang{\mathcal{A}_{r,\symCom}}$. The proof of Assertion \hyperref[item:AMDecompDFAs:rc]{(ii)} is complete.
\end{proof}

Next, we prove that all non-difficult words (words outside of $\opDiffWords{\mathcal{A}_\mathcal{M}}$) that are rejected by $\mathcal{A}_\mathcal{M}$ are easily rejected by these DFAs.

\begin{lemma} 
	\label{lem:AMDecompEasyWords}
	For every $w \in \Sigma^*$ such that $w \notin \opLang{\mathcal{A}_\mathcal{M}}$, it is true that
    \[
        w \notin \opDiffWords{\mathcal{A}_\mathcal{M}} 
        \implies
        w \notin \opLang{\mathcal{A}_h} \cap \bigcap_{r,\symCom} \opLang{\mathcal{A}_{r,\symCom}}.\lipicsEnd
    \]
\end{lemma}

\begin{proof}
	Let $w \in \Sigma^*$ with $w \notin \opLang{\mathcal{A}_\mathcal{M}}$ and $w \notin \opDiffWords{\mathcal{A}_\mathcal{M}}$. We prove $w \notin \opLang{\mathcal{A}_h} \cap \bigcap_{r,\symCom} \opLang{\mathcal{A}_{r,\symCom}}$.
	
	With $w \notin \opLang{\mathcal{A}_\mathcal{M}}$, exactly one of the assertions of \cref{lem:AMRejWords} holds with respect to $w$. With $w \notin \opDiffWords{\mathcal{A}_\mathcal{M}}$, this can not be Assertion \hyperref[item:AMRejWords:difficult]{(v)}. And if one of Assertions \hyperref[item:AMRejWords:initial]{(i)}, \hyperref[item:AMRejWords:undefined]{(ii)}, and \hyperref[item:AMRejWords:alpha]{(iv)} hold, then the run of $\AM$ on $w$ does not contain $h$, in which case it is easy to verify that $w \notin \opLang{\Ah}$. Thus, we only have to consider the case that Assertion \hyperref[item:AMRejWords:nontarget]{(iii)} holds, meaning that $w = w_1 \tB \tB w_2$ with $w_1 \in (\Sigma \setminus \{\tB\})^*$ so that $\delta(f,w_1) \in R \setminus T$. We prove that $w \notin \opLang{\Arc}$ for every $r \in R$ and every completion $\symCom$ of $\tau$.
	
	Let $r \in R$ and let $\symCom$ be a completion of $\tau$. Note that, with $w_1 \in (\Sigma \setminus \{\tB\})^*$ and $\delta(f,w_1) \in R \setminus T$, the runs of $\Arc$ and $\AM$ on $w_1$ are identical, as clearly no $\Pi$-transition undefined in $\mathcal{M}$ is used in that run. This then means $\delta_{r,\symCom}(f,w_1) = \delta(f,w_1) = r_i$ for some $r_i \in R \setminus T$, which immediately implies $\delta_{r,\symCom}(f,w) = \delta_{r,\symCom}(f,w_1 \tB \tB w_2) = \delta_{r,\symCom}(r_i, \tB \tB w_2) = \delta_{r,\symCom}(h, \tB w_2) = \delta_{r,\symCom}(\bot, w_2) = \bot$, meaning $w \notin \opLang{\Arc}$.
\end{proof}

Lastly, we show that every word $w_1 \tB x \tB \tB w_2 \in \opDiffWords{\mathcal{A}_\mathcal{M}}$ with $x \notin \Sync(\mathcal{M})$ is rejected by some $\mathcal{A}_{r,\symCom}$.

\begin{lemma} 
	\label{lem:AMDecompDiffWords}
	Let $w = w_1 \tB x \tB \tB w_2 \in \opDiffWords{\mathcal{A}_\mathcal{M}}$ with $x \notin \Sync(\mathcal{M})$. Let $r \in R$ and let $\symCom$ be a completion of $\tau$ so that $\tau_\symCom(r,x) \notin T$. Then $w \notin \opLang{\mathcal{A}_{r,\symCom}}$.\lipicsEnd
\end{lemma}

\begin{proof}
	Let $w = w_1 \tB x \tB \tB w_2 \in \opDiffWords{\mathcal{A}_\mathcal{M}}$ with $x \notin \Sync(\mathcal{M})$. Let $r \in R$ and let $\symCom$ be a completion of $\tau$ so that $\tau_\symCom(r,x) \notin T$. We prove $w \notin \opLang{\mathcal{A}_{r,\symCom}}$.
	
	Similarly to the observation in the proof of \cref{lem:AMDecompEasyWords}, the runs of $\Arc$ and $\AM$ on $w_1$ are identical, meaning $\delta_{r,\symCom}(f,w_1) = \delta(f,w_1) = f$, and implying $\delta_{r,\symCom}(f,w_1 \tB) = r$. By definition of $\Arc$, we then have $\delta_{r,\symCom}(r,x) = \tau_\symCom(r,x)$. With $\tau_\symCom(r,x) \notin T$, we therefore have $\delta_{r,\symCom}(f,w_1 \tB x) = \delta_{r,\symCom}(r,x) = r_i$ for some $r_i \in R \setminus T$. This immediately implies $\delta_{r,\symCom}(f,w) = \delta_{r,\symCom}(f,w_1 \tB x \tB \tB w_2) = \delta_{r,\symCom}(r_i, \tB \tB w_2) = \delta_{r,\symCom}(h, \tB w_2) = \delta_{r,\symCom}(\bot, w_2) = \bot$, meaning $w \notin \opLang{\Arc}$.
	
	We have proven $w \notin \opLang{\mathcal{A}_{r,\symCom}}$. The proof is complete.
\end{proof}

Together, \cref{lem:AMDecompEasyWords,lem:AMDecompDiffWords} imply $\opLang{\mathcal{A}_h} \cap \bigcap_{r,\symCom} \opLang{\mathcal{A}_{r,\symCom}} \subseteq \opLang{\mathcal{A}_\mathcal{M}}$ if $\Sync(\mathcal{M}) = \emptyset$. 
Combining this with \cref{lem:AMDecompDFAs}, we deduce that $\mathcal{A}_\mathcal{M}$ is composite if $\Sync(\mathcal{M}) = \emptyset$.

\subsection{If $\mathcal{A}_\mathcal{M}$ Composite then $\mathcal{M}$ Cannot be Synchronised}
\label{subsec:AMPrimeIfNonempty}
In this section, we shall assume that $\mathcal{A}_\mathcal{M}$ is composite and we will prove that $\Sync(\mathcal{M}) = \emptyset$.

For the remainder of \cref{subsec:AMPrimeIfNonempty}, we fix our attention on $x \in \Pi^+$. 
We will prove $x \notin \Sync(\mathcal{M})$ which implies that $\Sync(\mathcal{M}) = \emptyset$. 
Note that it is sufficient to consider $x \in \Pi^+$, as $x \notin \Sync(\mathcal{M})$ for some $x \in \Pi^+$ implies that not all states are accepting $T \neq R$, and thereby $\varepsilon \notin \Sync(\mathcal{M})$.
Towards proving $x \notin \Sync(\mathcal{M})$, we define $w_x \coloneqq \tA^{n+1} \tB x \tB \tB$. 
Note that $w_x \in \opDiffWords{\mathcal{A}_\mathcal{M}}$, meaning in particular that $w_x \notin \opLang{\mathcal{A}_\mathcal{M}}$. 

Given that $\mathcal{A}_\mathcal{M}$ is composite, there exists a DFA $\mathcal{B} = (S, \Sigma, s_I, \eta, G) \in \opDecompSet{\mathcal{A}_\mathcal{M}}$ with $w_x \notin \opLang{\mathcal{B}}$. Thanks to~\cref{lem:AMDecompSafetyWithSink}, we can assume, without loss of generality, that $\mathcal{B}$ is a minimal safety DFA with an accepting sink. Let $s_\top, s_\bot$ denote the accepting and rejecting sinks of $\mathcal{B}$. 
The idea is to extract, from this factor $\mathcal{B}$, a state $r \in R$ and a completion $\symCom$ of $\tau$ with $\tau_\symCom(r,x) \notin T$ which yields the desired conclusion: $x \notin \Sync(\mathcal{M})$.

Note that, in the sequel, having $x \neq \varepsilon$ is important as we will repeatedly use \hbox{$\delta(q,\tB x \tB \tB) \neq \bot$} for every $q \in \{g\} \cup R$, and this does not hold for $x = \varepsilon$.

For the sake of readability, we define:
\begin{align*}
    s_i & = \eta(s_I, \tA^i) \quad\quad(\text{for all } i \in \{1, \dots, n\}), \\
    s_f & = \eta(s_I, \tA^{n+1}), \\
    s_g & = \eta(s_I, \tA^{n+1} \tB), \text{ and}\\
    s_h & = \eta(s_I, \tA^{n+1} \tB x \tB). 
\end{align*}
Note that we only name the states here, we make no assumptions about them being distinct. Also note that every proper prefix of $w_x$ is accepted by $\AM$. As $\mathcal{B}$ is a minimal safety DFA with $\opLang{\AM} \subseteq \opLang{\mathcal{B}}$ and $w_x \notin \opLang{\mathcal{B}}$, every state reached by $\mathcal{B}$ on a proper prefix of $w_x$ is an accepting non-sink, and $\eta(s_I,w_x) = s_\bot$.
Now we actually prove more precise statements about the states visited during the run of $\mathcal{B}$ on $w_x$.

\begin{lemma} 
	\label{lem:BStates}
	The following assertions hold:
	\begin{romanenumerate}
		\item\label{item:BStates:distinct} The states $s_1, \dots, s_n, s_f, s_h$ are pairwise distinct and $s_g \in \{s_1, \dots, s_n\}$.
		\item\label{item:BStates:prefixes} $\eta(s_g, y) \in \{s_1, \dots, s_n\}$ holds for every prefix $y$ of $x$.\lipicsEnd
	\end{romanenumerate}
\end{lemma}

\begin{proof}
	We begin with Assertion \hyperref[item:BStates:distinct]{(i)}. First, we argue that $s_1, \dots, s_n, s_f, s_h$ are pairwise distinct:
	\begin{itemize}
		\item State $s_f$:
		Firstly, the states $s_f$ and $s_h$ are distinct because $\eta(s_h,\tB) = s_\bot$ while $\delta(f,\tA^{n+1} \tB) = \delta(f, \tB) \neq \bot$ implies $\eta(s_f, \tB) \neq s_\bot$.
		Secondly, let $i \in \{1,\dots,n\}$; the states $s_f$ and $s_i$ are distinct because $\eta(s_f, \tB x \tB \tB) = s_\bot$ while $\delta(f, \tA^i \tB x \tB \tB) = \delta(r_i, \tB x \tB \tB)  \neq \bot$ implies $\eta(s_i, \tB x \tB \tB) \neq s_\bot$.
		\item State $s_h$:
		Let $i \in \{1,\dots,n\}$. The states $s_h$ and $s_i$ are distinct because $\eta(s_h,\tB) = s_\bot$ while $\delta(f, \tA^i \tB) = \delta(r_i, \tB)  \neq \bot$ implies $\eta(s_i, \tB) \neq s_\bot$.
		\item State $s_i$ for $i \in \{1,\dots,n\}$:
		Let $j \in \{1,\dots,n\}$ with $i \neq j$. The states $s_i$ and $s_j$ are distinct because $\eta(s_i, \tA^{n+1-i} \tB x \tB \tB) = s_\bot$ while $\delta(f, \tA^j \tA^{n+1-i} \tB x \tB \tB) = \delta(r_j, \tA^{n+1-i} \tB x \tB \tB) \neq \bot$ implies $\eta(s_j, \tA^{n+1-i} \tB x \tB \tB) \neq s_\bot$.
	\end{itemize}
	In total, the states $s_1, \dots, s_n, s_f, s_h$ are pairwise distinct.
	
	Next, we argue that $s_g \in \{s_1, \dots, s_n\}$. Note that $s_g \in \{s_1, \dots, s_n\} \cup \{s_f, s_h\}$ has to hold because $|\{s_1, \dots, s_n\} \cup \{s_f, s_h\} \cup \{s_\top, s_\bot\}| = n+4 = |\AM|-1$, meaning that $s_1, \dots, s_n, s_f, s_h$ exhaust the non-sink state budget of $\mathcal{B}$.
	
	First, $s_g$ and $s_f$ are distinct because $\eta(s_f, \tB x \tB \tB) = s_\bot$ while $\delta(f, \tA^{n+1} \tB \tB x \tB \tB) = \delta(g, \tB x \tB \tB) \neq \bot$ implies $\eta(s_g, \tB x \tB \tB) \neq s_\bot$.
	Second, $s_g$ and $s_h$ are distinct because $\eta(s_h, \tB) = s_\bot$ while $\delta(f, \tA^{n+1} \tB \tB) = \delta(g, \tB) \neq \bot$ implies $\eta(s_g, \tB) \neq s_\bot$.
	Thus, we have $s_g \in \{s_1, \dots, s_n\} \cup \{s_f, s_h\}$ but $s_g \notin \{s_f, s_h\}$, implying $s_g \in \{s_1,\dots,s_n\}$.
	
	We have shown that $s_1, \dots, s_n, s_f, s_h$ are pairwise distinct and that $s_g \in \{s_1, \dots, s_n\}$. The proof of Assertion \hyperref[item:BStates:distinct]{(i)} is complete.
	
	Next, we consider Assertion \hyperref[item:BStates:prefixes]{(ii)}. Let $y$ be some prefix of $x$ and let $s_y = \eta(s_g,y)$. Clearly, $s_y$ is a non-sink because $\tA^{n+1} \tB y$ is a proper prefix of $w_x$. And as $s_1, \dots, s_n, s_f, s_h$ exhaust the non-sink budget of $\mathcal{B}$, we have $s_y \in \{s_1, \dots, s_n\} \cup \{s_f, s_h\}$. We prove $s_y \notin \{s_f, s_h\}$, which implies $s_y \in \{s_1, \dots, s_n\}$.
	
	First, $s_y$ and $s_f$ are distinct because $\eta(s_f, \tB x \tB \tB) = s_\bot$ while $\delta(f, \tA^{n+1} \tB y \tB x \tB \tB) = \delta(g, \tB x \tB \tB) \neq \bot$ implies $\eta(s_y, \tB x \tB \tB) \neq s_\bot$.
	Second, $s_y$ and $s_h$ are distinct because $\eta(s_h, \tB) = s_\bot$ while $\delta(f, \tA^{n+1} \tB y \tB) = \delta(g, \tB) \neq \bot$ implies $\eta(s_y, \tB) \neq s_\bot$.
	Thus, we have $s_y \in \{s_1, \dots, s_n\} \cup \{s_f, s_h\}$ but $s_y\notin \{s_f, s_h\}$, implying $s_y \in \{s_1,\dots,s_n\}$. The proof of Assertion \hyperref[item:BStates:prefixes]{(ii)} is complete.
\end{proof}

Additionally, we can make a statement about what $\Pi$-transitions are possible between the states $s_1, \dots, s_n$.

\begin{lemma} 
	\label{lem:BTransitions}
	Let $i \in \{1, \dots, n\}$ and $\pi \in \Pi$ with $\tau(r_i, \pi)$ defined. Let $j \in \{1, \dots, n\}$ be the value with $\tau(r_i, \pi) = r_j$. If $\eta(s_i, \pi) \in \{s_1, \dots, s_n\}$, then $\eta(s_i, \pi) = s_j$.\lipicsEnd
\end{lemma}

\begin{proof}
	Let $i \in \{1, \dots, n\}$ and $\pi \in \Pi$ with $\tau(r_i, \pi)$ defined. 
    Let \hbox{$j \in \{1, \dots, n\}$} be the value with $\tau(r_i, \pi) = r_j$. Assume that $\eta(s_i, \pi) \in \{s_1, \dots, s_n\}$. We prove $\eta(s_i, \pi) = s_j$.
	
	Let $k \in \{1, \dots, n\}$ with $\eta(s_i, \pi) = s_k$. Then we have in $\Bb$: 
    \begin{equation*}
        s_I \xrightarrow{\tA^i} s_i \xrightarrow{\pi} s_k \xrightarrow{\tA^{n+1-k}} s_f \xrightarrow{\tB x \tB \tB} s_\bot.    
    \end{equation*}
    This means that $\tA^i \pi \tA^{n+1-k} \tB x \tB \tB \notin \opLang{\mathcal{B}}$, which implies $\tA^i \pi \tA^{n+1-k} \tB x \tB \tB \notin \opLang{\AM}$.
	
	Now note that, for all $k' \in \{1, \dots, n\}$ with $k' \neq j$, we have in $\AM$: 
    \begin{equation*}
        f \xrightarrow{\tA^i} r_i \xrightarrow{\pi} r_j \xrightarrow{\tA^{n+1-k'}} r \in R \xrightarrow{\tB x \tB \tB} \top
    \end{equation*}
    This means that $\tA^i \pi \tA^{n+1-k'} \tB x \tB \tB \in \opLang{\AM}$, for all $k' \in \{1, \dots, n\}$ with $k' \neq j$.
	
	Thus, we have $\tA^i \pi \tA^{n+1-k} \tB x \tB \tB \notin \opLang{\AM}$, and also $\tA^i \pi \tA^{n+1-k'} \tB x \tB \tB \in \opLang{\AM}$, for every $k' \in \{1, \dots, n\}$ with $k' \neq j$. This immediately implies $k = j$ which completes the proof.
\end{proof}

Now we use~\cref{lem:BStates,lem:BTransitions} to extract fitting values for $r$ and $\symCom$ from $\mathcal{B}$, and to prove one final lemma.
With Assertion \hyperref[item:BStates:distinct]{(i)} of~\cref{lem:BStates}, we have $s_g \in \{s_1, \dots, s_n\}$. Let $k \in \{1, \dots, n\}$ with $s_g = s_k$. We define $r = r_k$.
Further, we define the completion $\symCom$ of $\tau$ as follows: 
\begin{itemize}
    \item for every $r_i \in R$ and for every $\pi \in \Pi$ with $\tau(r_i, \pi)$ undefined, let $\opCom{r_i, \pi} = r_j$ if $\eta(s_i, \pi) = s_j$ for some $j \in \{1,\dots,n\}$, and 
    \item let $\opCom{r_i, \pi}$ be an arbitrary state in $R$ otherwise (for example $\opCom{r_i, \pi} = r_1$).
\end{itemize}
Now we use \cref{lem:BStates} Assertion \hyperref[item:BStates:prefixes]{(ii)} and \cref{lem:BTransitions} to prove that states $s_i$ mirror the behaviour of states $r_i$.

\begin{lemma} 
	\label{lem:BRun}
	For every prefix $y$ of $x$, it holds that $\eta(s_g, y) = s_i$ where $i \in \{1, \dots, n\}$ with $\tau_\symCom(r_k, y) = r_i$.\lipicsEnd
\end{lemma}

\begin{proof}
	We prove the lemma by induction over the prefixes of $x$. For $y = \varepsilon$, we trivially have $\eta(s_g, y) = s_g = s_k$ and $\tau_\symCom(r_k, y) = r_k$. Now consider the prefix $y = y' \pi$ and assume that $\eta(s_g, y') = s_{i'}$ where $i' \in \{1, \dots, n\}$ with $\tau_\symCom(r_k, y') = r_{i'}$.
	Let $i \in \{1, \dots, n\}$ with $\tau_\symCom(r_k, y) = r_i$. Note that this means $\tau_\symCom(r_{i'}, \pi) = r_i$.
	We prove $\eta(s_{i'}, \pi) = s_i$ and thereby $\eta(s_g, y) = s_i$.
	
	Note that, with \cref{lem:BStates} Assertion \hyperref[item:BStates:prefixes]{(ii)}, we have $\eta(s_g, y) \in \{s_1, \dots, s_n\}$, meaning in particular that $\eta(s_{i'}, \pi) \in  \{s_1, \dots, s_n\}$.
	
	First, assume that $\tau(r_{i'}, \pi)$ is defined, meaning $\tau(r_{i'}, \pi) = r_i$. Then we immediately have $\eta(s_{i'}, \pi) = s_i$ with \cref{lem:BTransitions}.
	Second, assume that $\tau(r_{i'}, \pi)$ is undefined. Then $r_i = \tau_\symCom(r_{i'}, \pi) =  \opCom{r_{i'},\pi} = r_j$ where $j \in \{1,\dots,n\}$ with $\eta(s_{i'}, \pi) = s_j$. Thus, we have $\eta(s_{i'}, \pi) = s_i$.
	We have proven $\eta(s_{i'}, \pi) = s_i$ and thereby $\eta(s_g, y) = s_i$. By induction, the lemma holds, which completes the proof.
\end{proof}

We finalise our discussion by proving that $x$ is not accepted by $\mathcal{M}$ with completion $c$ starting from state $r_k$.

\begin{lemma} 
	\label{lem:xRej}
	It holds that $\tau_\symCom(r_k, x) \notin T$, which means that $x \notin \Sync(\mathcal{M})$.\lipicsEnd
\end{lemma}

\begin{proof}
	With \cref{lem:BRun} for $s_g = s_k$ and $y = x$, we have $\eta(s_k, x) = s_i$ where $i \in \{1, \dots, n\}$ with $\tau_\symCom(r_k,x) = r_i$.
	Using this, the run of $\mathcal{B}$ on $w_x = \tA^{n+1} \tB x \tB \tB$ is: 
    \begin{equation*}
        s_I \xrightarrow{\tA^{n+1}} s_f \xrightarrow{\tB} s_g = s_k \xrightarrow{x} s_i \xrightarrow{\tB} s_h \xrightarrow{\tB} s_\bot
    \end{equation*}
	Note in particular the latter part of the run, that is, $s_i \xrightarrow{\tB} s_h \xrightarrow{\tB} s_\bot$ implies $\tA^i \tB \tB \notin \opLang{\mathcal{B}}$ and therefore also $\tA^i \tB \tB \notin \opLang{\AM}$. By definition of $\AM$, this implies $r_i \notin T$, as we would otherwise have in $\AM$: 
    \begin{equation*}
        f \xrightarrow{\tA^i} r_i \xrightarrow{\tB} \top \xrightarrow{\tB} \top.
    \end{equation*}
	
	Thus, we have argued that $\tau_\symCom(r_k,x) = r_i \notin T$, immediately implying $x \notin \Sync(\mathcal{M})$.
\end{proof}
We have assumed that $\AM$ is composite, have selected some arbitrary $x \in \Pi^+$ and, with \cref{lem:xRej}, have proven that $x \notin \Sync(\mathcal{M})$. In total, we have therefore proven $\Sync(\mathcal{M}) = \emptyset$ if $\AM$ is composite.

\begin{proof}[Proof of~\cref{the:primeDFAExpSpaceHard}]
    Together, the results in \cref{subsec:AMCompositeIfEmpty} ($\AM$ composite if $\Sync(\mathcal{M}) = \emptyset$) and \cref{subsec:AMPrimeIfNonempty} ($\Sync(\mathcal{M}) = \emptyset$ if $\AM$ composite) prove that $\AM$ is prime if and only if $\Sync(\mathcal{M}) \neq \emptyset$. 
    As $\AM$ can clearly be constructed in polynomial time from $\mathcal{M}$, we have established a polynomial time reduction from synchronisation of DFA with parametric transitions to \probPrimeDFA{}.
    We therefore conclude that \probPrimeDFA{} is \expspace-hard.
\end{proof}

\bibliography{bib}

@inproceedings{Spenner26,
  author       = {Daniel Alexander Spenner},
  editor       = {Sayan Bhattacharya and
                  Danupon Nanongkai and
                  Michael Benedikt and
                  Gabriele Puppis},
  title        = {{D}eciding {DFA}-{P}rimality is {NP}-{H}ard},
  booktitle    = {53rd International Colloquium on Automata, Languages, and Programming,
                  {ICALP} 2026, Royal Holloway, University of London, Egham, United
                  Kingdom, July 7-10, 2026},
  series       = {LIPIcs},
  volume       = {374},
  pages        = {192:1--192:16},
  publisher    = {Schloss Dagstuhl - Leibniz-Zentrum f{\"{u}}r Informatik},
  year         = {2026},
  url          = {https://doi.org/10.4230/LIPIcs.ICALP.2026.192},
  doi          = {10.4230/LIPICS.ICALP.2026.192},
  note         = {Full version at \url{https://arxiv.org/abs/2605.07031v1}}
}

@article{KupfermanM15,
  author       = {Orna Kupferman and
                  Jonathan Mosheiff},
  title        = {Prime languages},
  journal      = {Inf. Comput.},
  volume       = {240},
  pages        = {90--107},
  year         = {2015},
  url          = {https://doi.org/10.1016/j.ic.2014.09.010},
  doi          = {10.1016/J.IC.2014.09.010}
}

@misc{SpennerSTACS27,
  author       = {Daniel Alexander Spenner},
  title        = {{DFAs} with {E}xponential {W}idth},
  year         = {2026},
  note         = {Research manuscript}
}

@inproceedings{JeckerKM20,
  author = {Isma{\"e}l Jecker and Orna Kupferman and Nicolas Mazzocchi},
  title = {Unary Prime Languages},
  booktitle = {45th International Symposium on Mathematical Foundations of Computer Science (MFCS 2020)},
  series = {LIPIcs},
  volume = {170},
  pages = {51:1--51:12},
  year = {2020},
  doi = {10.4230/LIPIcs.MFCS.2020.51}
}

@inproceedings{Spenner23,
  author = {Daniel Alexander Spenner},
  title = {Decomposing Finite Languages},
  booktitle = {48th International Symposium on Mathematical Foundations of Computer Science (MFCS 2023)},
  series = {LIPIcs},
  volume = {272},
  pages = {83:1--83:14},
  year = {2023},
  doi = {10.4230/LIPIcs.MFCS.2023.83}
}

@inproceedings{JeckerMW21,
  author = {Isma{\"e}l Jecker and Nicolas Mazzocchi and Petra Wolf},
  title = {Decomposing Permutation Automata},
  booktitle = {32nd International Conference on Concurrency Theory (CONCUR 2021)},
  series = {LIPIcs},
  volume = {203},
  pages = {18:1--18:19},
  year = {2021},
  doi = {10.4230/LIPIcs.CONCUR.2021.18}
}

@inproceedings{BerryHJ26,
  author = {Mathias Berry and Pierre-Cyrille H{\'e}am and Isma{\"e}l Jecker},
  title = {Decomposition of Automata Recognizing Ideals},
  booktitle = {37th International Conference on Concurrency Theory (CONCUR 2026)},
  series = {LIPIcs},
  volume = {391},
  pages = {16:1--16:18},
  year = {2026},
  doi = {10.4230/LIPIcs.CONCUR.2026.16}
}

@misc{Ruszil26,
  author = {Jakub Ruszil},
  title  = {From Synchronization to Primality Testing -- {DFA} Primality Is {PSPACE}-Hard},
  year   = {2026},
  note   = {arXiv:2612.03938},
  url    = {https://arxiv.org/abs/2612.03938}
}

\appendix

\label{sec:???}

\end{document}